\documentclass[%
    prd,
    reprint,
    nofootinbib,
    longbibliography,
    sortbib,
    amsmath,
    amssymb,
    10pt,
]{revtex4-2}

\usepackage{graphicx}
\usepackage{txfonts}

\usepackage{hyperref}
\usepackage[capitalize]{cleveref}
\hypersetup{
 colorlinks,
 linkcolor=blue,
 citecolor=blue,
 urlcolor=blue, 
 }
 \usepackage[normalem]{ulem}

\usepackage{orcidlink} 

\Crefname{figure}{Fig.}{Figs.}
\Crefname{Figure}{Fig.}{Figs.}
\crefname{table}{Table}{Tables}
\Crefname{Table}{Table}{Tables}
\crefname{section}{Sec.}{Secs.}
\Crefname{Section}{Sec.}{Secs.}
\crefname{appendix}{App.}{Apps.}
\Crefname{appendix}{App.}{Apps.}
\crefname{subappendix}{App.}{Apps.}   
\Crefname{subappendix}{App.}{Apps.}

\usepackage{mathtools}

\usepackage{color}

\definecolor{color1}{RGB}{191, 0, 255}

\renewcommand{\vec}[1]{{\mathbf{#1}}}
\newcommand{\gvec}[1]{\boldsymbol{#1}}

\newcommand{\veps}{{\varepsilon}}

\def\d{{\mathrm d}}

\def\O{{\mathcal O}}

\begin{document}

\title{The long-term impact of large-amplitude initial magnetic fields in binary neutron star mergers}

\author{T. Celora\,\orcidlink{0000-0002-6515-3644}$^{1,2,3}$, C. Palenzuela\,\orcidlink{0000-0003-0634-531X}$^{1,2}$, D. Vigan\'o\,\orcidlink{0000-0001-7795-6850}$^{3,4}$, R. Aguilera-Miret\,\orcidlink{0000-0003-0608-8309}$^{5}$ and A. Guseva\,\orcidlink{0000-0003-2831-184X}$^{6,4}$}

\affiliation{$^1$ Departament de Física,  Universitat  de  les  Illes  Balears,  Palma  de  Mallorca, E-07122,  Spain}

\affiliation{$^2$ Institute of Applied Computing \& Community Code (IAC3), Palma  de  Mallorca, E-07122,  Spain}

\affiliation{$^3$Institut de Ci\`encies de l'Espai (ICE-CSIC), Campus UAB, 08193 Cerdanyola del Vallès, Barcelona, Spain}

\affiliation{$^4$ Institut d’Estudis Espacials de Catalunya (IEEC), 08860 Castelldefels, Barcelona, Spain}

\affiliation{$^5$ University of Hamburg, Hamburger Sternwarte, Gojenbergsweg 112, 21029, Hamburg, Germany}

\affiliation{$^6$ Department of Fluid Mechanics, Universitat Politècnica de Catalunya, BarcelonaTech (UPC), Barcelona 08019, Spain}


\begin{abstract}
Magnetic fields are central to jet launching in binary neutron star merger remnants.
These fields are amplified and reorganised by magnetohydrodynamic turbulence, which remains prohibitively expensive to resolve in long-term numerical-relativity simulations.
A common way to sidestep the initial amplification phase is to start the long-term evolution from a strong magnetic field, whose topology is usually idealised as purely poloidal. 
We investigate how this choice affects the subsequent dynamics. 
We propose to initialise the field with the ``Kazantsev'' spectrum expected from a turbulent dynamo driven by the Kelvin--Helmholtz instability, here calibrated to reach the saturated state of a previous large-eddy simulation. 
We compare the long-term evolution of a long-lived hypermassive neutron star remnant initialised with this set-up with a strong, purely poloidal field, keeping everything else identical. 
Between the two, we find a delay of $\O(100\,\mathrm{ms})$ in the evolution of several diagnostics relevant to jet-launching physics, accompanied by a slower build-up of the large-scale field.
This indicates that, for strong initial fields, the topology leaves a long-lasting imprint on the dynamics, with unrealistic large-scale poloidal configurations biasing simulations towards earlier and easier jet launching.
Thus, a Kazantsev-type configuration appears as a better choice for exploring the long-term behaviour of merger remnants at limited computational cost.
\end{abstract}


\maketitle

\section{Introduction}

The first gravitational-wave (GW) detection of a binary neutron star (BNS)
merger and its associated electromagnetic (EM) counterpart \cite{gw170817,gw170817a} demonstrated the great potential of such events for fundamental physics discoveries \cite{ShibataHotokezaka2019reviewBNS,RadiceBernuzziPerego2020dynamics,Metzger2020review,Lattimer2021review}.
In particular, the short gamma-ray burst (sGRB) detected roughly $1.7\,\mathrm{s}$ after the GW event conclusively demonstrated that BNS merger remnants can launch relativistic jets that power the gamma-ray flash \cite{NakarGRBrev2020}.

Yet, key questions remain unsettled, among them the nature of the engine powering the jet \cite{Ciolfi2020review}. 
Two scenarios are typically considered. 
In the black-hole--disk scenario, the BNS merger remnant collapses to a black hole surrounded by an accretion disk before the jet is launched; in the alternative, a long-lived remnant hosting a magnetar-level magnetic field is the engine. 
Distinguishing between them matters beyond jet physics, since the time before collapse also controls the neutrino and wind irradiation of the ejecta, and hence their composition and the r-process yields and colour of the associated kilonova \cite{Metzger2018,Radice2018longlived}.

Answering these fundamental questions is challenging, as we are dealing with a complex, multi-scale and multi-physics process that can only be explored via numerical-relativity simulations \cite{BaiottiRezzolla2017reviewBNS,ShibataHotokezaka2019reviewBNS,RadiceBernuzziPerego2020dynamics}.
The different physical ingredients entering the problem are hard to disentangle, both from one another and from numerical effects, because of the highly dynamical and nonlinear nature of the system.
In particular, magnetohydrodynamic (MHD) turbulence and the physical processes feeding it are key, as magnetically driven models of sGRBs require strong, coherent magnetic fields that dominate the dynamics in the funnel region of the
prospective jet.
Among several possible mechanisms, there is ample evidence that the Kelvin--Helmholtz instability (KHI) is very efficient at amplifying magnetic fields within a few ms of the merger, via a KHI-driven turbulent dynamo \cite{priceRosswog2006,Kiuchi2015KHI,gutierrez2026turbulentdynamo_zoomin,beattie2026KHI}.
The magnetorotational instability (MRI) is another process often invoked \cite{BalbusHawleyRev1998,siegel2013MRI,Kiuchi2018paper}, even though recent work suggests that the post-merger magnetic field topology may suppress it or limit its efficiency early on, thereby delaying its impact \cite{celora2026MRIgradientsB,CeloraMRI}. 
Recently, evidence has also emerged for dynamo mechanisms at play in the remnant, driving the build-up of a large-scale magnetic field, either of the Tayler--Spruit type \cite{reboul2025TS,ng2026taylor_spruitPM} or an $\alpha\Omega$ dynamo \cite{Kiuchi_dynamo24}.

MHD turbulence at merger and in the post-merger is not only a key ingredient but also a key challenge, given the gap between the expected dissipation scale and the scales that can practically be resolved with the most advanced numerical codes and computing infrastructures~\cite{RadiceHawke2024review}.
Different strategies can be, and have been, adopted to tackle this challenge.
One option is to combine ``extreme'' resolutions (with grid spacings of order $\O(10\,\mathrm{m})$ or less) with high-order methods \cite{Kiuchi2015KHI,Kiuchi2018paper,kiuchi2026magnetar}, although the computational cost restricts such simulations to relatively short time-scales.
Large-eddy simulation (LES) modelling \cite{Schmidt2025LESastroreview,RadiceHawke2024review}, in which the effects of the unresolved scales are accounted for through a subgrid model, instead represents a practical way forward given limited resources, particularly for long-term evolutions.
Despite the additional difficulties that arise at the (general) relativistic level~\cite{EyinkDrivas2018SRturbulence,celoraCovariantApproachRelativistic2021,celoraCovariantApproachRelativistic2024a,celoraHigherlevelLargeeddyFiltering2024a,Celora2026actionfiltering}, relativistic extensions of this strategy have already demonstrated its effectiveness~\cite{Radice2017GRLES,Carrasco2020gradient,Vigano2020gradientGR,Palenzuela2022,AguileraMiret2022universality}.

A common way to sidestep the cost of resolving the initial amplification phase is to initialise longer-term, lower-resolution simulations with a strong magnetic field, whose intensity is set to values typically expected after saturation of the KHI-driven dynamo. 
Often, however, the topology is idealised, typically as purely poloidal. 
This matters because, although initial conditions of realistic amplitude appear to be largely erased by the turbulent amplification \cite{AguileraMiret2022universality,aguilera2025robustness}, a field that is strong from the outset bypasses this phase and may therefore retain the imprint of its imposed topology.
Here we argue that its topology is also a key ingredient, particularly for the build-up of the large-scale field and the associated observables.

In this work, we aim to shed light on this aspect by focusing on the role played by the topology of the initial magnetic field.
To this end, we have performed long-term simulations of a BNS merger resulting in a long-lived hypermassive neutron star (HMNS).
In particular, we initialise the magnetic field with the so-called ``Kazantsev'' spectrum, as expected from a KHI-driven turbulent dynamo.
This spectrum has been consistently found in studies of this phase adopting different numerical schemes and strategies~\cite{Palenzuela2022,gutierrez2026turbulentdynamo_zoomin,kiuchi2026magnetar}.
We further calibrate the initial data so that both the magnitude and the spectral properties of the field are quantitatively comparable to those found after the saturation of the KHI-driven phase in the previous LES run of~\cite{AguileraMiret2024}.
We contrast these simulations with a baseline model commonly adopted in the literature, in which the magnetic field is initially strong and purely poloidal, and compare their outcomes over long time-scales.
As the only difference between the simulations is the magnetic-field initial data, we focus on the magnetic-field properties of the merger remnant and on key diagnostics relevant to jet launching.
Our analysis highlights how the rather idealised topology commonly used to initialise large-amplitude magnetic fields in numerical-relativity simulations can have a significant impact on the long-term magnetic-field dynamics, the large-scale field build-up and the associated observables.

The paper is laid out as follows: in \cref{sec:SimSetup} we summarise the numerical methods adopted and the initial data set-up for the new runs. 
We discuss in \cref{sec:analysis} the diagnostic quantities we consider and present our results in \cref{sec:results}. 
We draw our conclusions in \cref{sec:conclusions}.

\section{Simulation setup and parameter space}\label{sec:SimSetup}
In this section we describe the numerical setup and the simulations carried out for this work. 
The numerical methods we adopt have been discussed extensively in previous works, and we therefore only review them briefly in \cref{sec:methods}. 
We then describe the binary initial data in \cref{sec:BinaryID}, and discuss in \cref{sec:KazantsevID} the construction of magnetic-field initial data with a Kazantsev spectrum. 
Finally, in \cref{sec:simulation_summary} we present the simulations performed for this work, together with their calibration to the previous LES run.

\subsection{Evolution equations and numerical methods}\label{sec:methods}

The spacetime geometry is given by the Einstein equations, which we write as a hyperbolic evolution system using the covariant conformal Z4 (CCZ4) formulation~\cite{Alic2012,Bezares2017}.
The Z4 formulation extends the Einstein equations with an additional four-vector $Z_\mu$, which measures the deviation from the solutions of the original equations. 
The coordinates are fixed with the standard 1+log slicing condition for the lapse function~\cite{Bona1995} and a Gamma-driver condition for the shift vector~\cite{Alcubierre2003}. These gauge choices have been used extensively in our previous simulations of neutron-star binaries and are robust during both the inspiral and the post-merger evolution.

The magnetised perfect fluid is described by the equations of general relativistic ideal magnetohydrodynamics (GRMHD)~\cite{Shibata2016,Palenzuela2015} for the 
primitive fields $\{\rho, Y_e, T, v^i, B^i\}$, namely the rest-mass density, the electron fraction, the temperature, the velocity vector and the magnetic field. They are written in conservation form, as a set of balance laws, for the conserved variables $\{D, DY_e, \tau, S_i, B^i\}$. These are, respectively, the rest-mass density, the density of electron fraction, the energy density (with the rest-mass contribution subtracted), the momentum density, and the magnetic field, all measured by Eulerian observers.
The conservation form is essential to capture shocks and other discontinuities correctly with the high-resolution shock-capturing (HRSC) methods described below.
The divergence-free condition of the magnetic field is not enforced exactly by the numerical scheme. It is instead controlled with the hyperbolic divergence-cleaning approach~\cite{Dedner2002,Liebling2010}: the induction equation is augmented with an additional scalar field $\phi$, which propagates the divergence errors away at a finite speed and damps them at the same time.

The recovery of the primitive fields from the conserved ones requires, first, a closure relation for the pressure as a function of the other thermodynamic fields, commonly known as the equation of state (EoS). It then requires solving a set of non-linear algebraic equations involving the primitive and the conserved fields.
In this work we employ the tabulated, temperature-dependent DD2 EoS~\cite{Hempel2010,Typel2010}. It provides the pressure, the specific internal energy and the remaining thermodynamic quantities as functions of $(\rho, T, Y_e)$, so that thermal effects and changes in composition are included consistently during the evolution.
The conversion from the conserved to the primitive fields is performed with our own internal implementation of the robust procedure of the \textsc{RePrimAnd} library~\cite{Kastaun2021}. The procedure was originally designed for analytic EoS, and our implementation extends it to tabulated, finite-temperature EoS~\cite{Cheong2021,Palenzuela2025}. Its main advantage is that it reduces the inversion to a one-dimensional root-finding problem in a rescaled variable, which is bracketed analytically. As a result, a solution always exists and is found for any physically admissible set of conserved variables, even in regions of very low density or very high magnetisation.

As is usual in HRSC schemes, the region outside the stars is filled with an atmosphere, i.e.\ a relatively tenuous, low-density fluid. It is necessary to prevent the failure of the numerical schemes in near-vacuum regions.
Whenever the density obtained after the primitive recovery falls below a threshold value, the fluid at that point is reset to the atmosphere values: a constant small density, zero velocity, and the temperature and electron fraction of the atmosphere, with the remaining thermodynamic quantities computed consistently from the EoS. Additional safeguards keep the specific internal energy, the velocity and the electron fraction within the physically allowed range covered by the EoS table.
The simulations presented in this work do not include any sub-grid-scale model, i.e.\ they are not large-eddy simulations, nor do they include neutrino transport.

All these equations are solved with the code \textsc{MHDuet}~\cite{Palenzuela2025}, which has been used in many of our previous works (see, e.g.,~\cite{AguileraMiret2020,Palenzuela2022,AguileraMiret2022universality,AguileraMiret2023,AguileraMiret2024} and references therein).
\textsc{MHDuet} is generated automatically by the platform \textsc{Simflowny}~\cite{Arbona2013,Arbona2018,Palenzuela2021}. Starting from a high-level description of the evolution equations and of the numerical schemes, \textsc{Simflowny} produces the code required to evolve them using parallelisation and adaptive mesh refinement.
The equations are discretised with the method of lines, so that the spatial and temporal discretisations can be treated separately.
The spatial derivatives in the Einstein equations are computed with fourth-order-accurate centred finite-difference operators, and the advection terms associated with the shift use one-sided upwind stencils. The Einstein equations are supplemented with sixth-order Kreiss--Oliger dissipation~\cite{Calabrese2004}, which filters the high-frequency modes not resolved by the grid.
The fluid equations are solved with an HRSC method based on the Lax--Friedrichs flux-splitting formula~\cite{Shu1998}, combined with the fifth-order monotonicity-preserving reconstruction method MP5~\cite{Suresh1997}. This combination provides high accuracy in the smooth regions of the flow and avoids spurious oscillations near shocks and near the stellar surface.
The semi-discrete system is integrated in time with a fourth-order Runge--Kutta scheme, with a sufficiently small time step $\Delta t \le 0.4\,\Delta x$, where $\Delta x$ is the grid spacing of each refinement level.

The computational domain is covered by a hierarchy of nested refinement levels, each with twice the resolution of the next coarser one. The levels can be fixed in space (fixed mesh refinement, FMR) or adapt dynamically to the evolution of the system (adaptive mesh refinement, AMR).
Since the grid is vertex-centred, the data on a coarse level are restricted from the finer one by direct copy of the coincident points. Conversely, high-order Lagrangian interpolation is used to fill the boundaries of the finer levels from the coarser ones.
Each level is evolved with its own time step, using Berger--Oliger sub-cycling in time~\cite{Berger1984}. The boundary data of the finer levels at intermediate times are obtained from the Runge--Kutta stages of the coarser level, so that the order of accuracy of the time integrator is not reduced at the refinement boundaries~\cite{McCorquodale2011,Mongwane2015}.
A complete description and assessment of the numerical methods implemented in \textsc{MHDuet}, including a large suite of tests, can be found in~\cite{Palenzuela2018,Vigano2019,Palenzuela2025}.

\subsection{Binary initial data}\label{sec:BinaryID}

The initial data consist of an equal-mass, irrotational binary neutron star in quasi-circular orbit, computed with the \texttt{FUKA} initial data solver~\cite{Papenfort2021}, which is built on the \texttt{KADATH} spectral library~\cite{Grandclement2010} and solves the constraint equations in the extended conformal thin-sandwich formulation.
Each star has a gravitational (ADM) mass in isolation of $M = 1.2625\,M_\odot$ and a baryon mass of $M_b = 1.368\,M_\odot$, giving a total mass $M_{\rm tot} = 2.525\,M_\odot$ and mass ratio $q = 1$.
The stars are described by the same DD2 EoS adopted for the evolution (cf.\ \cref{sec:methods}), using its cold, neutrinoless $\beta$-equilibrium slice to construct the initial configuration.
The binary is set at an initial coordinate separation of $d = 26\,M_\odot \simeq 38.4\,{\rm km}$, corresponding to an orbital angular velocity $\Omega = 1.065 \times 10^{-2}\,M_\odot^{-1}$, i.e.\ an initial gravitational-wave frequency $f_{\rm GW} = \Omega/\pi \simeq 688\,{\rm Hz}$.
The residual orbital eccentricity is reduced by means of the iterative procedure implemented in \texttt{FUKA}, which corrects the orbital frequency and introduces a radial infall velocity ($\dot{a} = -5.09 \times 10^{-5}$).

The spectral solution is then interpolated onto the evolution grid, where the matter is evolved with the full temperature- and composition-dependent DD2 table, initialised at a uniform temperature $T = 0.05\,{\rm MeV}$.
The region outside the stars is filled with the atmosphere described in \cref{sec:methods}, with a rest-mass density $\rho_{\rm atm} = 10^{-14}$ in code units ($\simeq 6 \times 10^{3}\,{\rm g\,cm^{-3}}$).
These initial data are common to all the new simulations presented in this work, which differ only in the magnetic field added on top of them, as described next.

\subsection{Kazantsev magnetic field initial data}\label{sec:KazantsevID}

The Kazantsev spectrum describes the magnetic energy spectrum during the kinematic phase of a small-scale turbulent dynamo \cite{Rincon2019dynamo,BrandenburgSubramanian2005,Kazantsev1968}.
In the Kazantsev--Kraichnan model, a Gaussian, homogeneous, isotropic, non-helical velocity field that is $\delta$-correlated in time amplifies a weak magnetic field at scales below the flow's integral (forcing) scale.
The resulting magnetic spectrum peaks at small scales and, for wavenumbers below the peak, scales as $\varepsilon_B(k)\propto k^{3/2}$.
Here we use this Kazantsev spectrum as a physically motivated prescription for a small-scale seed magnetic field.

Although the evolved variable of our numerical scheme is the magnetic field itself, the seed field is constructed from a vector potential, so that the resulting field is divergence-free to discretization errors of the derivative operators on the grid.
Around the centre $\vec x_s$ of the region to be magnetised we write the vector potential as a finite superposition of $N$ plane waves,
\begin{equation}
    \vec A(\vec x) = \mathcal{A}\,\omega(\vec x)\,\mathcal{N} \sum_{n=1}^N A_n\,\hat{\gvec\varepsilon}_n\,\cos\!\left[\vec k_n\cdot (\vec x - \vec x_s) + \theta_n\right]\;,
    \label{eq:kaz_A}
\end{equation}
where $\vec k_n = k_n \hat{\vec k}_n$ has a direction $\hat{\vec k}_n$ drawn uniformly on the unit sphere, and $\theta_n$ is a phase drawn uniformly from $[0, 2\pi)$.
The constant
\begin{equation}
    \mathcal{N} = \left(\frac{1}{2}\sum_{n=1}^N A_n^2\right)^{-1/2}
\end{equation}
normalises the root-mean-square of the sum to unity, so that the overall strength of the field is controlled by the single parameter $\mathcal{A}$.
The envelope 
\begin{equation}
    \omega(\vec x) = 
        \max\left(p(\vec x) - f_p\,p_{\rm vac},\, 0\right) \;,
\end{equation}
follows the fluid pressure $p$ at the time the field is inserted. 
It localises the field in the dense interior, where the pressure exceeds a threshold $f_p\,p_{\rm vac}$ set relative to the atmospheric pressure $p_{\rm vac}$, and makes it vanish continuously towards the low-density outer layers.

The polarisation of each mode is transverse, $\hat{\gvec\varepsilon}_n \perp \vec k_n$, so that every mode satisfies the Coulomb gauge.
To this end, we construct an orthonormal basis  $\{\hat{\vec e}_1,\hat{\vec e}_2\}$ of the plane orthogonal to $\hat{\vec k}_n$ (cf. \cref{app:Spectradetails}), and fix the polarisation by a random angle $\psi_n$ drawn uniformly from $[0, 2\pi)$,
\begin{equation}
    \hat{\gvec\varepsilon}_n = \cos\psi_n \, \hat{\vec e}_1 + \sin\psi_n \, \hat{\vec e}_2 \;.
\end{equation}

The mode amplitudes are chosen so that the magnetic field has the required Kazantsev slope.
We draw the wavenumbers uniformly in logarithmic space, $\log k_n \in [\log k_{\rm min}, \log k_{\rm max})$, so that each mode samples a wavenumber interval $\Delta k_n \propto k_n$.
Since the amplitude of the corresponding magnetic mode is $k_n A_n$, requiring that each mode carries the spectral content of its interval gives
\begin{equation}
    \frac{k_n^2 A_n^2}{2} \simeq \varepsilon_B(k_n)\,\Delta k_n \propto k_n^{3/2}\, k_n \;
    \quad\Longrightarrow\quad A_n \propto k_n^{1/4} \;,
\end{equation}
which corresponds to magnetic amplitudes $\propto k_n^{5/4}$.
We use $N = 10^4$ modes with $k_{\rm min} = 0.1$ and $k_{\rm max} = 50$ in code units, which correspond to wavelengths between $\approx 93\,\rm km$ and $\approx 0.19\,\rm km$.
All random numbers are generated with a fixed seed, so the realisation is reproducible and identical on all MPI processes.

The potential~\eqref{eq:kaz_A} is evaluated analytically at the nodes of every refinement level.
The densitised magnetic field $\sqrt{\gamma}\,B^i$ is then obtained by taking the curl of $\vec A$ with sixth-order centred finite differences, with $\gamma$ the determinant of the metric.
The divergence of the field thus vanishes up to discretisation error.
The divergence-cleaning scalar is initialised to zero.
The fluid primitives and the spacetime are left unchanged, and the momentum and energy densities are recomputed to include the magnetic contribution.
In the simulations considered here, the field is inserted shortly after merger, at $t - t_{\rm mer} \approx 1\,{\rm ms}$. 
We therefore apply the construction once, centred on the remnant, $\vec x_s = (0,0,0)$, with $\mathcal{A} = 1$, $f_p = 10^8$, $p_{\rm vac} = 7.49\times 10^{-20}$ (i.e.\ a pressure threshold of $\approx 4.2\times10^{27}\,{\rm dyn\,cm^{-2}}$).

\subsection{Tuning Kazantsev initial data}\label{sec:simulation_summary}

This work is mostly based on two binary neutron star simulations, both of which result in a long-lived hypermassive neutron star remnant. 
We follow the evolution of each system from merger until the remnant reaches an approximately quasi-stationary state, with conditions favourable for jet launching.
We refer to them as Poloidal and Kazantsev.
The only difference between them is the initial magnetic field.
The Poloidal simulation is our baseline model, as its initial magnetic field follows the setup most widely used in the literature: a purely poloidal, high-amplitude field ($\max{B} = 5\cdot10^{16}\,{\rm G}$).
In contrast, the Kazantsev simulation is initialised using a magnetic field following a Kazantsev spectrum (cf. \cref{sec:KazantsevID}) with $\max{B} = {\cal O} (10^{16})\,{\rm G}$, which aims to mimic the topology obtained after saturation of the small-scale turbulent dynamo driven by the Kelvin--Helmholtz instability.
As we aim to compare the impact of large-amplitude initial magnetic fields on timescales of order $\O(100\,{\rm ms})$, these simulations were performed at moderate resolution ($120\,{\rm m}$ on the finest mesh-refinement level).

The main reason for initialising the Kazantsev runs with a Kazantsev spectrum is to avoid having to fully resolve small scales appearing during the Kelvin-Helmholtz instability at the merger, which would be extremely expensive. We therefore calibrate the initial field strength of the Kazantsev simulations against a previous run that used an LES gradient-model numerical scheme \cite{AguileraMiret2024}.
It is important to stress that this LES run used different binary parameters, a different EoS and, clearly, some correction to the evolution equations arising from the gradient sub-grid model.
We therefore use it to calibrate the new Kazantsev runs, and we compare against it in the spectral analysis and evolution bearing in mind that the comparison is more qualitative than quantitative.
In contrast, the new Poloidal and Kazantsev runs allow for a fair comparison, since they differ only in their seed magnetic field.
As such, the differences we observe and discuss cannot be attributed to any setup choice.
In \cref{app:kaz_low_HR} we describe two additional simulations with a lower-amplitude Kazantsev seed field ($\max{B} = 4\cdot 10^{15}\,{\rm G}$).
The first has the same resolution as the runs above and is evolved up to $\approx 100\,{\rm ms}$, i.e.\ not until quasi-stationarity; we use it to check the trends observed in the Kazantsev simulation.
The second is a shorter run with the same initial data but twice the resolution ($60\,{\rm m}$ on the finest level), which we use to verify that the obtained results are robust and do not depend strongly on the resolution.
The magnetic-field properties of all the simulations considered in this work are summarised in \cref{tab:sim_summary}.

\begin{table*}
    \centering
    \caption{Summary of the magnetic-field properties for the different configurations.}
    \label{tab:sim_summary}
    \begin{tabular}{l|c|c|c|c|c}
        \hline
        Configuration &  Max $B$ (G) & Average $B$ (G) & $B$ structure & $t_{\rm set}$ - $t_{\rm contact}$ (ms) & $t_{\rm end}$ - $t_{\rm contact}$ (ms)\\
        \hline
        Poloidal & $5 \times 10^{16}$ & $4 \times 10^{15}$ & Poloidal & $-1$ &135 \\
        Kazantsev & $10^{16}$ & $5 \times 10^{14}$ & Kazantsev spectrum & $+1$ & 200\\
        LES small seed & $5 \times 10^{12}$ & $10^{11}$ & Poloidal & $-1$ & 250\\
        \hline
        Kazantsev Low amp. & $4 \times 10^{15}$ & $2 \times 10^{14}$ & Kazantsev spectrum & $+1$ & 100 \\
        Kazantsev Low amp. HR &  $4 \times 10^{15}$ & $2 \times 10^{14}$ & Kazantsev spectrum & $+1$ & 25 \\
        \hline
    \end{tabular}
\end{table*}

An important aspect worth commenting on is the time, relative to the contact time of the two neutron stars, at which the initial data is set up.
Following common practice, the Poloidal run field is set up just before the binary merges, specifically $1\rm ms$ before contact.
In contrast, the Kazantsev field is set up slightly after contact, specifically $1\rm ms$ after.
We do so because numerical experiments showed that setting it up before merger, as for the Poloidal run, causes the intended spectrum to be lost on a very short timescale ($\lesssim 1\rm ms$).
A detailed investigation of the origin of this is beyond the scope of the present work.
Our main aim here is rather to set up the Kazantsev run so that the resulting magnetic spectrum is comparable to the one observed in the previous, more highly resolved LES run, which was itself initialised with a realistic average seed field strength of $\O(10^{11}\,{\rm G})$.

\begin{figure}
    \centering
    \includegraphics[width=\linewidth]{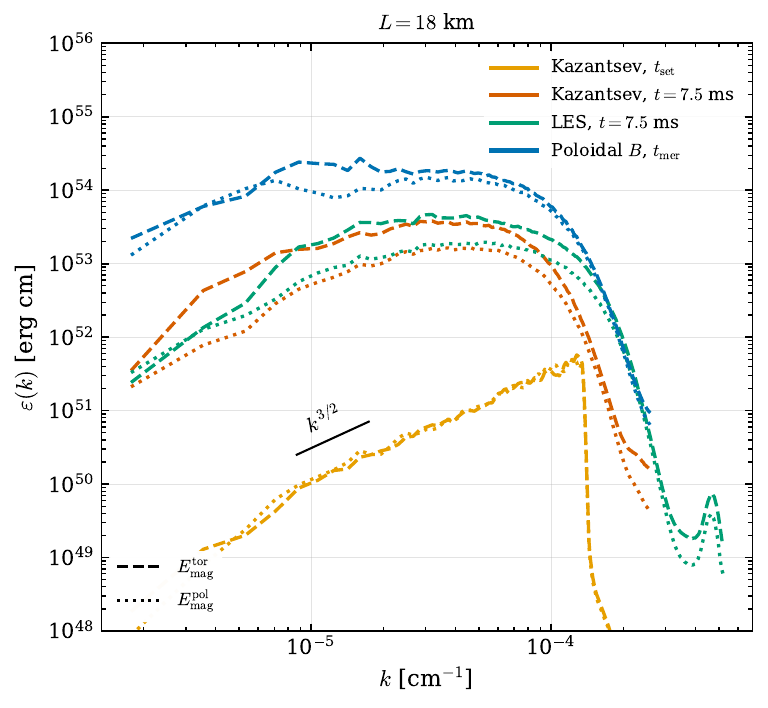}
    \caption{\textit{Calibration of the Kazantsev seed field against the LES simulation.}
    Toroidal magnetic (dashed) and poloidal magnetic (dotted) energy spectra, computed in a Cartesian box of half-width $L=18\rm km$ around the densest part of the remnant.
    The Kazantsev run is shown at the time the initial data is set up ($t_{\rm set}$, yellow) and after merger ($t=7.5\rm ms$, orange), and is compared to the LES run at the same time (aqua).
    For reference, we also show the spectra of the Poloidal run at merger (blue), where a strong, purely poloidal field is set up $1\rm ms$ before contact.
    The black segment indicate the Kazantsev ($k^{3/2}$) scalings.}
    \label{fig:Spectral_calibration}
\end{figure}

In \Cref{fig:Spectral_calibration} we compare the magnetic energy spectra, split into poloidal and toroidal contributions, of the different runs at early post-merger times.
The figure shows that the Kazantsev simulation is calibrated such that its magnetic spectrum is comparable to that of the previous LES run at $\approx 7.5\rm ms$ after merger.
The figure also reports the spectrum at the time the seed field is set up, which displays the sought-after Kazantsev spectrum, as well as the spectrum of the Poloidal run at merger.
The latter shows, in particular, that the spectral properties of the magnetic field at merger already differ considerably from those observed $5-10\rm ms$ after merger in the LES run, once the Kelvin-Helmholtz-driven turbulent dynamo has saturated.
All spectra in the figure are computed in a Cartesian box of half-width $18\rm km$ covering the densest part of the merger remnant.
We provide further details on how the spectra are computed and used for the calibration to the previous LES run in \cref{app:Spectradetails}. 

\section{Diagnostic quantities}\label{sec:analysis}

We now discuss the quantities used in the following to compare the Poloidal and Kazantsev simulations.
Magnetically driven models of sGRBs generically require a strong and coherent large-scale magnetic field.
To assess whether the long-lived merger remnant provides conditions favourable to the launching of a relativistic jet, we consider the plasma inverse beta parameter, $\beta^{-1}$, and the electromagnetic Poynting luminosity.
We then introduce the spectral transfer functions, which we use to investigate the evolution of the magnetic energy spectrum.

\subsection{Magnetic field strength and Poynting luminosity}\label{sec:diag_strength}

The inverse beta parameter is defined as
\begin{equation}\label{eq:relinverse_beta}
    \beta^{-1} = \frac{P_{\rm mag}}{P_{\rm fl}} = \frac{b^2}{2p} \;, \quad b^2 = \frac{B^2}{W^2} + (B^i v_i)^2\;,
\end{equation}
where $p$ is the fluid pressure, $B^i$ is the magnetic field measured by the Eulerian observers, and $b^\mu$ is the magnetic field in the frame comoving with the fluid, which moves with three-velocity $v^i$ and Lorentz factor $W$.
It measures whether the magnetic pressure dominates the dynamics over the fluid pressure, and is therefore a key quantity to understand whether and where the magnetic field can be considered ``strong''.

To compute the electromagnetic Poynting luminosity, we consider the electromagnetic part of the ideal GRMHD stress-energy tensor,
\begin{equation}
    T^{\mu\nu}_{iMHD}= b^2 u^\mu u^\nu  + \frac{1}{2}b^2 g^{\mu\nu} - b^\mu b^\nu \;,
\end{equation}
and compute its flux along the funnel through horizontal discs $S(z)$,
\begin{equation}
    P(z,t) = - {\rm sgn}(z)\int_{S(z)}dxdy\sqrt{-g} \;(T_{iMHD})^z_{\;t} \;.
\end{equation}
Specifically, we consider the two discs at fixed vertical distance $\pm|z|$ from the centre of mass and radius $|z|\tan\theta_0$, which bound a double cone of half-opening angle $\theta_0$.
From the net power through these surfaces we reconstruct the isotropic-equivalent vertical Poynting luminosity,
\begin{equation}
    L_{\rm iso} = \frac{P_+ + P_-}{1-\cos\theta_0} \;,
\end{equation}
where $P_\pm = P(\pm|z|,t)$ is the net outward power through the disc at $\pm|z|$.

\subsection{Spectra and transfer functions}\label{sec:diag_transfer}

The magnetic energy spectra are computed from the Fourier transform of the Eulerian magnetic field as detailed in \Cref{app:Spectradetails} and, besides the total spectrum, we also consider its poloidal and toroidal parts, defined through a $\vec k$-space decomposition.
To investigate the spectral evolution we look at the relevant transfer functions, reviewing first their definition and meaning in the Newtonian context and then discussing their generalisation to GRMHD.

The spectral transfer function $T_B(\vec k)$ is the time derivative of the magnetic spectral energy,
\begin{equation}
    T_B(\vec k) = \partial_t \varepsilon_B(\vec k)  = \frac{1}{2}\partial_t \left(\tilde{\vec B}^*\cdot \tilde{\vec B}\right) = \text{Re}\left[(\partial_t \tilde{\vec B})\cdot \tilde{\vec B}^*\right]\;.
\end{equation}
To evaluate it, we write the Newtonian MHD induction equation as
\begin{equation}\label{eq:induction_expanded}
    \partial_t \vec B = (\vec B \cdot \nabla)\vec u  - (\vec u \cdot \nabla)\vec B - \vec B (\nabla\cdot \vec u)\;,
\end{equation}
where the three terms on the right-hand side are the stretching, advection and compressibility contributions to the evolution of the magnetic field; the last is often neglected under the assumption of incompressible flows.
Taking the Fourier transform of the right-hand side we obtain 
\begin{align}\label{eq:total_transfer_expanded}
    T_B(\vec k) &= \text{Im}\int\d^3 \vec q \, \Big\{ \nonumber\\
    &\quad -\left[\tilde{\vec B}(\vec q)\cdot (\vec k -\vec q) \right] \left[\tilde{\vec u}(\vec k -\vec q)\cdot \tilde{\vec B}^*(\vec k)\right] \nonumber\\
    &\quad +\left[\tilde{\vec u}(\vec q)\cdot (\vec k -\vec q) \right] \left[\tilde{\vec B}(\vec k -\vec q)\cdot \tilde{\vec B}^*(\vec k)\right] \nonumber\\
    &\quad +\left[\tilde{\vec u}(\vec k - \vec q)\cdot (\vec k -\vec q) \right] \left[\tilde{\vec B}(\vec q)\cdot \tilde{\vec B}^*(\vec k)\right] \Big\}\;,
\end{align}
in which the first, second and third terms are the stretching, advection and compressibility contributions, respectively.
The transfer function thus measures how the non-linear terms in the induction equation contribute to the evolution of the magnetic spectral energy.

We are also interested in splitting the total transfer into poloidal and toroidal contributions.
We then expand the magnetic and velocity fields into poloidal/toroidal/longitudinal contributions and write the right-hand side of \cref{eq:induction_expanded} as a non-linear differential operator $\mathcal N$, with Fourier transform $\tilde{\mathcal N}$.
Noting that the poloidal and toroidal basis vectors $\hat e_P,\,\hat e_T$ depend only on $\vec k$, we have
\begin{equation}
    \partial_t \tilde{B}_P= \hat e_P\cdot \tilde{\mathcal N} \;, \quad \partial_t \tilde{B}_T= \hat e_T\cdot \tilde{\mathcal N}\;.
\end{equation}
As a result, we can expand the total transfer into poloidal and toroidal contributions,
\begin{equation}
    T_B(\vec k) = T_B^P(\vec k) + T_B^T(\vec k)\;, 
\end{equation}
with 
\begin{equation}
    T_B^{P,T} = \text{Re}\left[(\partial_t \tilde{B}_{P,T})\cdot \tilde{B}_{P,T}^*\right]\;,
\end{equation}
where the explicit expressions can be obtained by inserting poloidal and toroidal magnetic components into \cref{eq:total_transfer_expanded}.
We note that each term receives contributions from both components, i.e.\ toroidal-into-toroidal and poloidal-into-toroidal transfer, and similarly for the poloidal case.

In the GRMHD context, we can work out similar expressions directly in terms of the magnetic field and fluid velocity measured by the Eulerian observers.
Defined in this way, the transfer function connects directly to the spectra of the Eulerian fields.
To see this more clearly, we write the ideal GRMHD induction equation as \cite{andersson2022GRMHD}
\begin{multline}
    (\partial_t - \mathcal{L}_\beta )B^i = B^m D_m (\alpha v^i) \\- \alpha v^m D_m B^i - B^i D_m (\alpha v^m) + \alpha K B^i \;,
\end{multline}
where $v^i$ is the spatial velocity measured by the Eulerian observers, $\alpha$ is the lapse, and the first three terms on the right-hand side are the direct analogues of the stretching, advection and compressibility terms of the Newtonian induction equation.
We can therefore define GRMHD analogues of the Newtonian transfer functions, including the poloidal-toroidal split, and use them to investigate differences in the spectral evolution of the different runs.
Our focus here is on the energy transfer from the fluid (kinetic) degrees of freedom to the magnetic ones.
We therefore consider only the terms of the induction equation that involve the fluid velocity and neglect the contributions that arise from the spacetime geometry, namely the shift term $\mathcal{L}_\beta B^i$ and the extrinsic curvature term $\alpha K B^i$.
These terms have no Newtonian counterpart and describe an exchange between the metric and the magnetic field rather than between the fluid and the magnetic field.
We expect them to be subdominant for the dynamics considered here.

\subsection{Net transfer diagnostics}\label{sec:diag_net}

To summarise the trends in the transfer functions, we consider the net transfer flux
\begin{equation}
    \Pi_B(k) = \int_{k_{\rm min}}^k\d k'\,T_B(k') \;,
\end{equation}
where $T_B(k)$ is the transfer function integrated over shells of radius $k$.
A positive (negative) value of $\Pi_B(k)$ indicates that modes with $k'<k$ gain (lose) energy on net.
Given a threshold wavenumber $k_{\rm th}$ we separate large-scale from small-scale net transfer through
\begin{equation}
    \Pi_B^{\rm large}=\Pi_B(k_{\rm th})\;, \qquad \Pi_B^{\rm small}=\Pi_B(k_{\rm max})-\Pi_B(k_{\rm th})\;.
\end{equation}
A further summary diagnostic is the large-scale share of the net transfer,
\begin{equation}
    f_L = \frac{\Pi_B^{\rm large}}{\Pi_B^{\rm large} + \Pi_B^{\rm small}} \;.
\end{equation}
Being dimensionless, it allows for a fairer comparison across simulations with different magnetic field amplitudes.
Since the total net transfer is positive in all our runs, the sign of $f_L$ is the sign of $\Pi_B^{\rm large}$.
Values $|f_L|\approx 1$ indicate that the net transfer is dominated by large scales, which gain energy for $f_L>0$ and lose it for $f_L<0$.
Values $|f_L|\approx 0$ indicate that the small-scale transfer dominates.

\section{Results}\label{sec:results}

\begin{figure*}
    \centering
    \includegraphics[width=\linewidth]{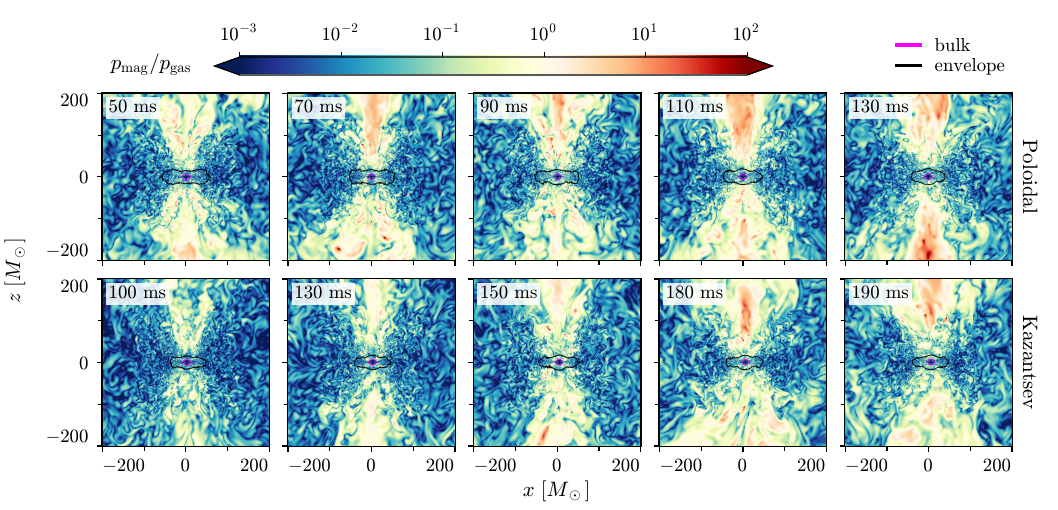}
    \caption{\textit{Plasma $\beta^{-1}$ in the Poloidal (top) and Kazantsev (bottom) simulations.} Each panel shows a slice in the $x$--$z$ plane of the relativistic inverse plasma beta, $\beta^{-1}$. Columns show five snapshots at $t - t_{\rm mer} = 50,\,70,\,90,\,110,\,130\,\rm ms$ (Poloidal) and $100,\,130,\,150,\,180,\,190\,\rm ms$ (Kazantsev) after merger. The diverging colourmap is centred on equipartition, $\beta^{-1}=1$: orange/red regions are magnetically dominated, while green/blue regions are fluid-pressure dominated. Magenta and black contours enclose the bulk and the envelope of the remnant, respectively.}
    \label{fig:inv_beta_all}
\end{figure*}

We first assess whether the two simulations develop conditions favourable to jet launching, using the inverse beta parameter and the Poynting luminosity introduced in \cref{sec:diag_strength}.
The panels of \Cref{fig:inv_beta_all} show two-dimensional slices perpendicular to the equatorial plane of the remnant, within a region of $300\,\rm km$ side centred on the centre of mass, at different times during the evolution.
The top row corresponds to the Poloidal simulation, while the bottom row to the Kazantsev run, at representative times after merger.
The figure shows that in the Poloidal simulation the magnetic field dominates in the ``funnel'', i.e.\ along the prospective jet-launching axis, already at $\approx 50\,\rm ms$ after merger, and remains so until $\approx 130\,\rm ms$, when the simulation is stopped.
In contrast, the Kazantsev simulation does not show a magnetically dominated funnel in the first $100\,\rm ms$ after merger.
Continuing the run to $\approx 200\,\rm ms$ after merger, we observe a similarly magnetically dominated funnel from $\gtrsim 150\,\rm ms$ onwards.
Here we only comment on these simple visualisations; in \cref{app:funnel_averages} we discuss in more detail the results obtained by averaging over the funnel region, for several funnel opening angles.
This more quantitative diagnostic confirms the trend discussed above: the LES-calibrated Kazantsev run achieves conditions comparable to those of the Poloidal run with a delay of $\approx 100\,\rm ms$, i.e.\ from $\gtrsim 150\,\rm ms$ after merger.

\begin{figure*}
	\centering
    \includegraphics[width=0.8\linewidth]{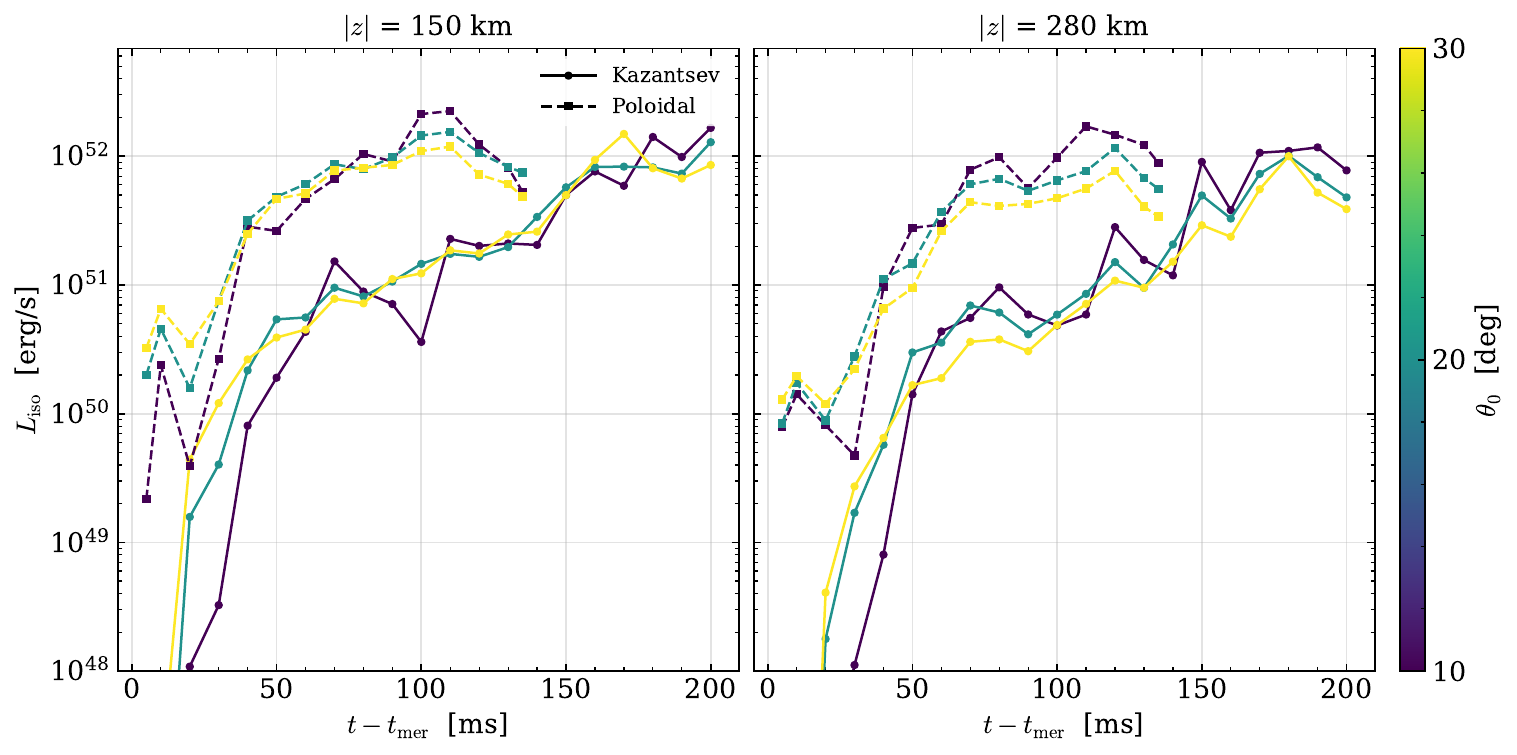}
    \caption{\textit{Isotropic-equivalent vertical Poynting luminosity.} Time evolution of $L_{\rm iso}$ through a double cone of half-opening angle $\theta_0 = 10^\circ,\,20^\circ,\,30^\circ$ at $|z|=150\,\rm km$ (left) and $280\,\rm km$ (right), for the Poloidal (dashed) and Kazantsev (solid) simulations.}
    \label{fig:poynting_all}
\end{figure*}

The same trend is observed when considering the Poynting luminosity. 
We first observe that the luminosity curves at a given time as a function of the vertical distance $|z|$ are generically fairly flat in both cases at late times $\O(100\rm ms)$, although those for the Poloidal run appear so already after $50\rm ms$ after merger. 
This indicates that the electromagnetic energy flux is carried outwards without substantial net loss or gain between different heights.
In \cref{fig:poynting_all} we show the Poynting luminosity as a function of time. In particular, we observe that the curves corresponding to different opening angles largely overlap for each individual simulation, and that those of the Kazantsev run lie roughly one order of magnitude below those of the Poloidal run in the first $100\,\rm ms$ after merger.
Upon continuing the Kazantsev run to $200\,\rm ms$ after merger, luminosities comparable to those of the Poloidal run are eventually reached from $\gtrsim 150\,\rm ms$ onwards.
Taken together, these diagnostics show that the Kazantsev run reaches conditions comparable to those of the Poloidal run, but with a delay of $\approx 100\,{\rm ms}$.

\subsection{Magnetic field spectral evolution}\label{sec:spectral_evol}

We now compare the different simulations focusing on the spectral properties of the magnetic field.
We do so because the main difference across the simulations lies in the spectral properties of the initial magnetic field.
Furthermore, the spectral analysis measures the magnetic energy budget at large scales, which provides a further diagnostic of the conditions favourable to the launching of a relativistic jet.
We present here the main results of the spectral analysis and give further details in \cref{app:Spectradetails}.
Since the initial data of the Kazantsev run is calibrated to the previous LES run, we include the latter here.

\begin{figure*}
	\centering
	\includegraphics[width=0.99\linewidth]{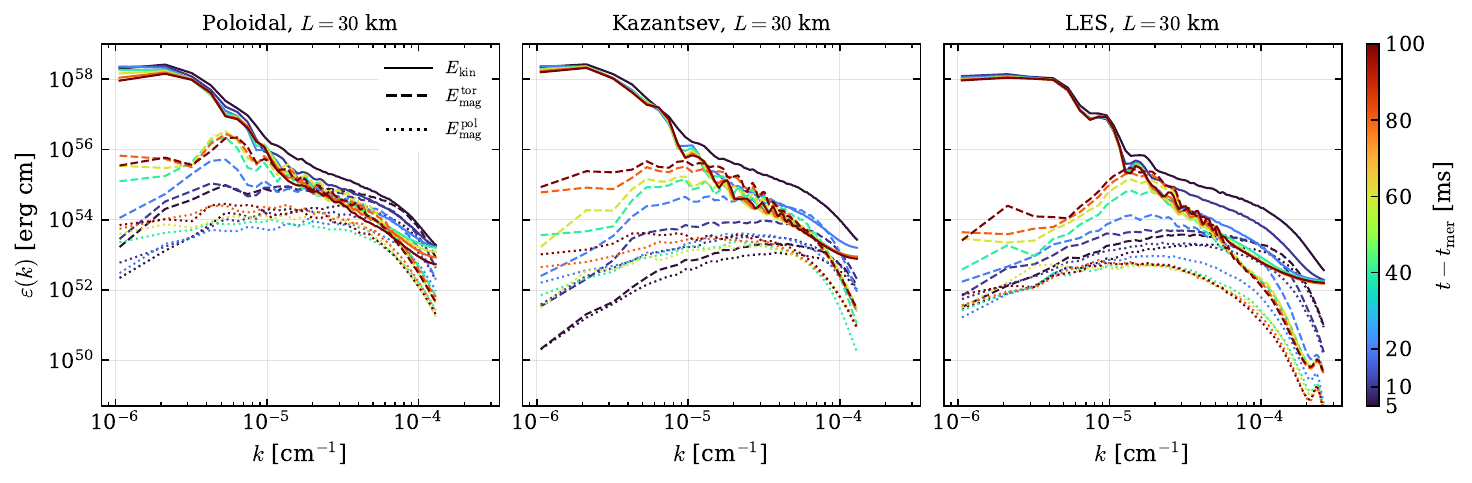}\\
	\includegraphics[width=0.99\linewidth]{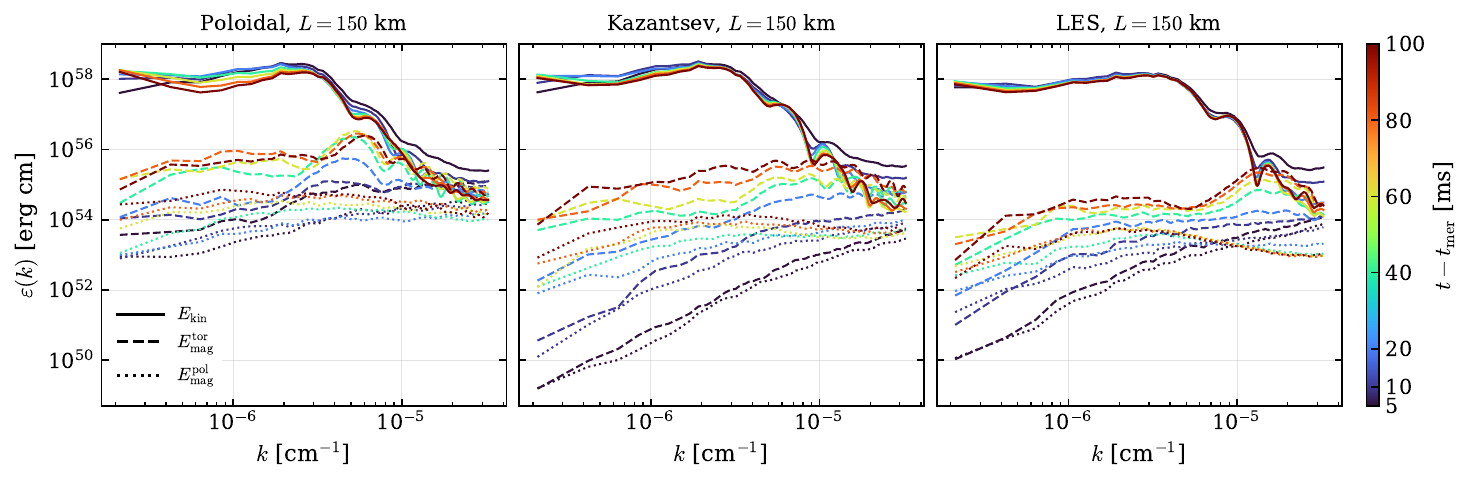}
	\caption{\textit{Spectral evolution during the first $100\,\rm ms$ after merger.} Isotropic-equivalent spectra are computed in Cartesian boxes of half-width $L=30\,\rm km$ (top row) and $L=150\,\rm km$ (bottom row), centred on the centre of mass. Columns correspond to the Poloidal, Kazantsev and LES runs (left to right). Solid, dashed and dotted lines show the kinetic, toroidal magnetic and poloidal magnetic spectra, respectively. Colours indicate the time after merger, shown at $5, 10, 20, 40, \dots, 100\,\rm ms$. }
	\label{fig:spectra_evolution_L30_150}
\end{figure*}

We first compare, in \cref{fig:spectra_evolution_L30_150}, the spectral evolution across the different runs during the first $100\,\rm ms$ after merger, separating the magnetic spectra into poloidal and toroidal contributions.
The comparison is carried out in two Cartesian boxes of half-widths $30\,\rm km$ and $150\,\rm km$.
The former covers the densest part of the remnant, while the latter extends to larger distances and partially covers the regions over which the plasma-beta parameter and the Poynting flux were computed.

\paragraph{Poloidal run.}
Starting with the smaller box, the poloidal spectrum is roughly constant at intermediate wavenumbers centered on $k\approx 10^{-5}\,\rm cm^{-1}$ already $5\,\rm ms$ after merger.
Over time the curves flatten further, and the spectral energy grows only mildly during the first $100\,\rm ms$.
In contrast, the toroidal spectrum, which is almost identical to the poloidal one at merger (cf.\ \cref{fig:Spectral_calibration}), grows much more rapidly: within the first $5\,\rm ms$ it increases by roughly an order of magnitude at intermediate scales, and it continues to grow over the first $100\,\rm ms$.
Notably, the toroidal spectrum develops a well-defined peak at $k\approx 5\cdot 10^{-6}\,\rm cm^{-1}$ (corresponding to scales of about $10\,\rm km$).
Following the evolution until the end of this run ($135\,\rm ms$ after merger), we find that the peak becomes less well defined, i.e.\ the large-scale toroidal spectrum flattens out at late times.
Meanwhile, the kinetic energy spectrum retains its qualitative shape, showing a conversion of kinetic into magnetic energy that leads, from $20\,\rm ms$ onwards, to equipartition with the toroidally dominated magnetic energy at scales $k\gtrsim 10^{-5}\,\rm cm^{-1}$.

\paragraph{Kazantsev run.}
The poloidal spectrum initially follows the Kazantsev slope and gradually flattens over time.
During the first $100\,\rm ms$ it does not reach the values of $\sim 10^{54}\,\rm erg\,cm$ that the Poloidal run reaches already at $50\,\rm ms$ after merger.
The toroidal component also flattens over time and grows more rapidly than the poloidal one.
However, it does not develop a well-defined peak, and the values reached in the first $100\,{\rm ms}$ are about $10^{55}\,{\rm erg\,cm}$, i.e.\ an order of magnitude below the Poloidal run toroidal peak.
As we continue the Kazantsev run until $200\,\rm ms$ after merger we still do not find a well-defined peak; instead, the toroidal spectrum shows a consistent drop at the same scales where the Poloidal run exhibits its toroidal peak.
As in the Poloidal run, we observe (over-)equipartition between the toroidal and kinetic spectra at scales $k\gtrsim 10^{-5}\,\rm cm^{-1}$, although this occurs later, at $\gtrsim 50\,\rm ms$ after merger, and the over-equipartition is more pronounced but extends over a slightly smaller range of scales.

\paragraph{LES run.}
Two things stand out when looking at the evolution of the spectra. 
First, the poloidal spectrum initially loses energy rapidly at small scales ($k\gtrsim 5\cdot 10^{-5}\,\rm cm^{-1}$) and then hardly evolves from $\approx 30\,\rm ms$ onwards.
Second, the toroidal spectrum develops a well-defined peak at $k\approx 2\cdot 10^{-5}\,\rm cm^{-1}$, i.e.\ at a larger wavenumber (smaller scale) than the peak of the Poloidal run.
At smaller scales, $k\approx 10^{-4}\,\rm cm^{-1}$, the toroidal spectrum decays more rapidly than in both the Kazantsev and Poloidal runs.

Overall, the trends and features discussed are confirmed in the larger Cartesian box of half-width $150\,\rm km$.
This supports the robustness of the identified features, and suggests that spatial inhomogeneities are mild enough for the smaller cube to be representative.

\begin{figure*}
	\centering
	\includegraphics[width=0.49\linewidth]{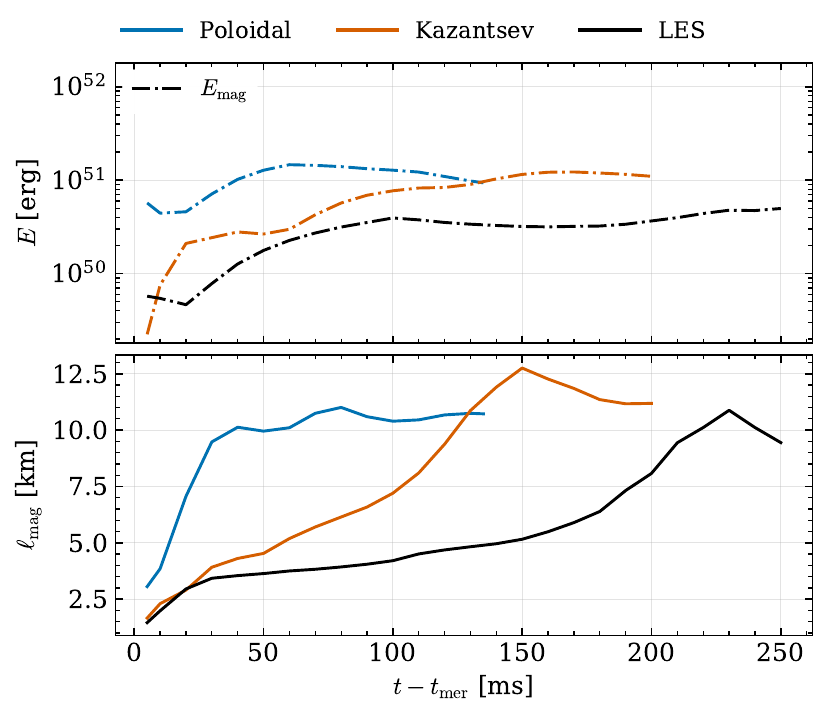}
	\includegraphics[width=0.49\linewidth]{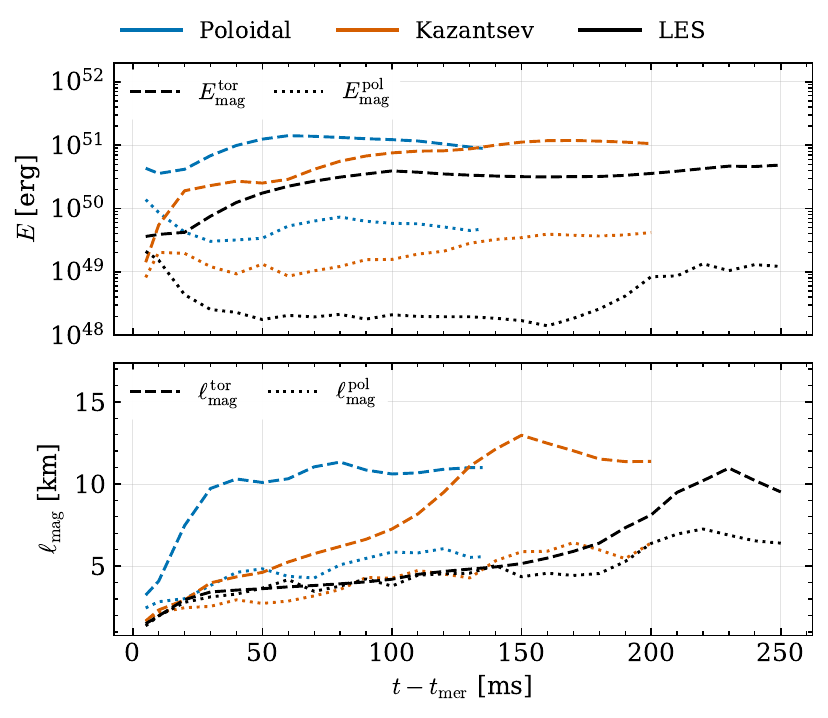}
	\caption{\textit{Evolution of the magnetic energy and of the characteristic scale of the magnetic field.} Each plot shows the magnetic spectral energy $E_{\rm mag}$ (top) and the characteristic scale $\ell_{\rm mag}$ (bottom) as functions of time after merger. The left plot refers to the total magnetic field, the right plot to its toroidal (dashed) and poloidal (dotted) components. Colours distinguish the runs, as indicated in the legend. All quantities are computed from magnetic spectra in a box of half-width $L=30\,\rm km$.}
	\label{fig:ch_scale_magnetic}
\end{figure*}

Beyond the spectra, we characterise the runs through the evolution of the characteristic scale of the magnetic field, $\ell_{\rm mag}$, defined as the mean wavelength averaged with the magnetic energy spectrum as weight.
Interestingly, the evolution of $\ell_{\rm mag}$ displays a delay similar to that observed above for the Poynting luminosity and the inverse plasma beta $\beta^{-1}$.
\Cref{fig:ch_scale_magnetic} shows $\ell_{\rm mag}$ over the full duration of each simulation, either for the total magnetic field (left) or split into poloidal and toroidal contributions (right).
The curves are obtained from spectra computed in the smaller box of half-width $30\,\rm km$.
Similar results are obtained with the larger box.
In the Poloidal run, $\ell_{\rm mag}$ grows rapidly, reaching $\approx 10\,\rm km$ at $\approx 30$--$40\,\rm ms$ after merger, and then stabilises around this value.
In the Kazantsev run $\ell_{\rm mag}$ grows more slowly, and eventually reaches values similar to those of the Poloidal run at about $150\,\rm ms$ after merger and then saturates around them.
In the LES run, $\ell_{\rm mag}$ grows even more slowly before $150\,{\rm ms}$ after merger; after that it grows at a pace similar to the Kazantsev run, eventually reaching the values found in all the other runs.
Separating the poloidal and toroidal contributions, we find that the trends discussed above are driven by the toroidal component, while the poloidal characteristic scale grows very little and remains approximately constant at $\approx 5\,{\rm km}$.

\subsection{Magnetic field spectral transfer functions}\label{sec:spectral_transfer}

We now compare the different runs through the magnetic spectral transfer functions introduced above.
We do not evaluate the $\vec k$-space convolution in \cref{eq:total_transfer_expanded} directly.
Instead, as is commonly done when computing transfer functions in pseudo-spectral turbulence studies, we evaluate the non-linear terms on the right-hand side of the induction equation in real space, Fourier transform the result, and contract it with the complex conjugate of the transformed magnetic field.
We present isotropic-equivalent transfer functions, obtained by binning all modes within a given spherical shell, analogously to the isotropic-equivalent spectra (cf.\ \cref{app:Spectradetails}).

The transfer functions differ in one respect from the spectra of \cref{sec:spectral_evol}.
The spectra are computed by clipping the simulation data to a Cartesian box, so their time evolution is also affected by the dynamics in the vicinity of the box.
The transfer function instead sums the contributions of the non-linear terms for the modes contained in the box, and therefore quantifies how magnetic energy is redistributed and amplified within it.

\begin{figure*}
	\centering
	\includegraphics[width=0.99\linewidth]{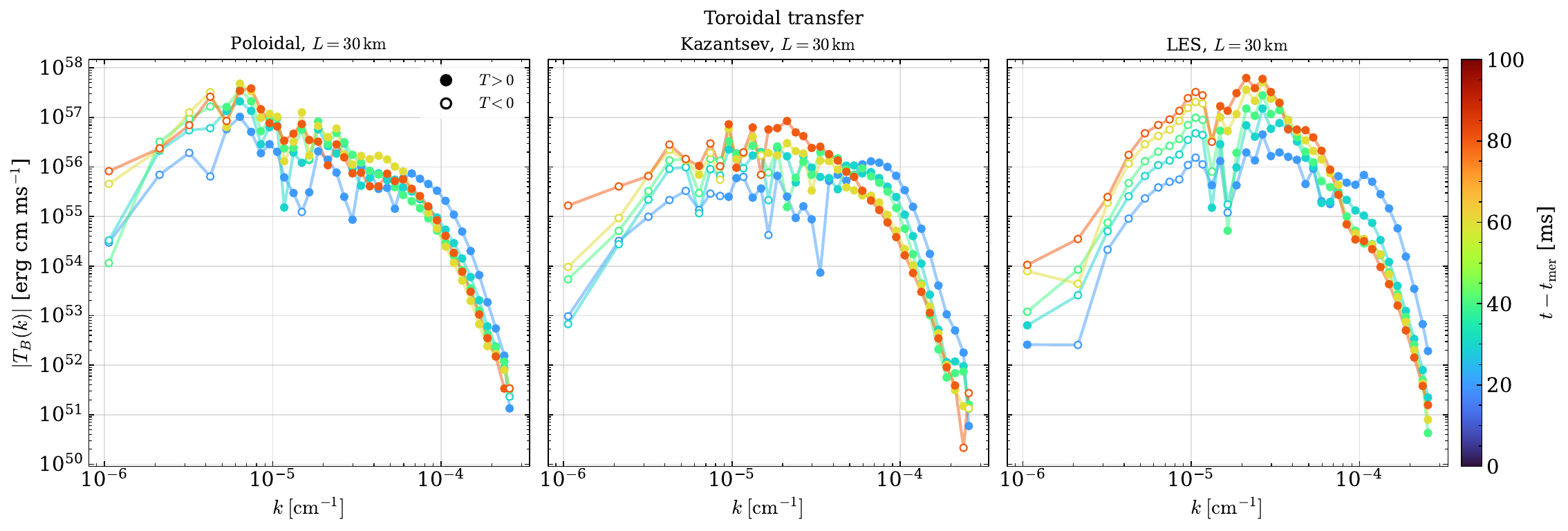}
	\includegraphics[width=0.99\linewidth]{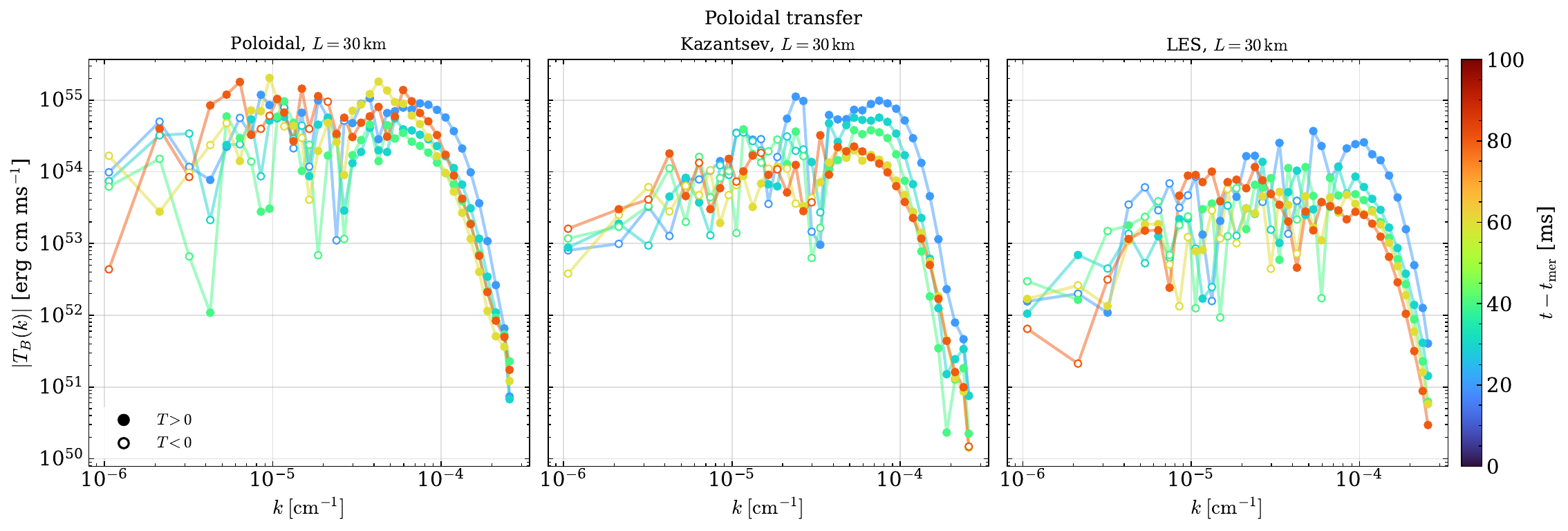}\\
	\caption{\textit{Isotropic-equivalent magnetic transfer functions at selected times in the first $100\,\rm ms$ after merger.} The toroidal (top) and poloidal (bottom) transfer functions $T_B(k)$, i.e.\ the contribution of the non-linear terms to the rate of change of the corresponding spectra, are computed in a box of half-width $L=30\,\rm km$. Columns correspond to the Poloidal, Kazantsev and LES runs (left to right). Colours indicate the time after merger ($20$, $40$, $60$ and $80\,\rm ms$). Absolute values are shown, with filled (empty) markers for positive (negative) values.}
	\label{fig:transfer_comparison_L30}
\end{figure*}

We focus here on the box of half-width $30\,\rm km$; the results for the larger box of half-width $150\,\rm km$ are broadly similar, showing the same hierarchy between runs and the same qualitative trends. 
\Cref{fig:transfer_comparison_L30} shows the toroidal and poloidal transfer functions at selected times during the first $100\,\rm ms$ after merger.
Since the transfer can be positive or negative at a given wavenumber, filled (empty) markers indicate positive (negative) values.
In all runs the toroidal transfer exceeds the poloidal one by roughly two orders of magnitude, in line with the toroidally dominated spectra.
The poloidal transfer is positive at small scales but fluctuates in sign at large scales at all times shown.
The toroidal transfer in the Poloidal run is positive for $k\gtrsim 10^{-5}\,\rm cm^{-1}$ from $t\gtrsim 20\,\rm ms$ and peaks at values above $10^{57}\,\rm erg\,cm\,ms^{-1}$ at $k\approx 5$--$7\cdot 10^{-6}\,\rm cm^{-1}$.
This is where the sign changes, and it coincides with the location of the peak in the corresponding spectrum.
In the Kazantsev run, the toroidal transfer at early times fluctuates in sign (or is negative) at $k\lesssim 2\cdot10^{-5}\,\rm cm^{-1}$ and has a positive peak at smaller scales.
At later times it evolves towards the Poloidal run shape, with the largest values at $k\approx 10^{-5}\,\rm cm^{-1}$.
However, it never reaches the values of the Poloidal run, remaining about an order of magnitude lower.
We interpret the latter as the effect of the stronger small-scale initial magnetic field.
The LES run has a nearly stationary shape, with negative transfer for $k\lesssim 10^{-5}\,\rm cm^{-1}$ and positive transfer at smaller scales, consistent with the location of its spectral peak at $k\approx 2\cdot 10^{-5}\,\rm cm^{-1}$.
Its peak values are comparable to those of the Poloidal run.

\begin{figure*}
	\centering
	\includegraphics[width=0.9\linewidth]{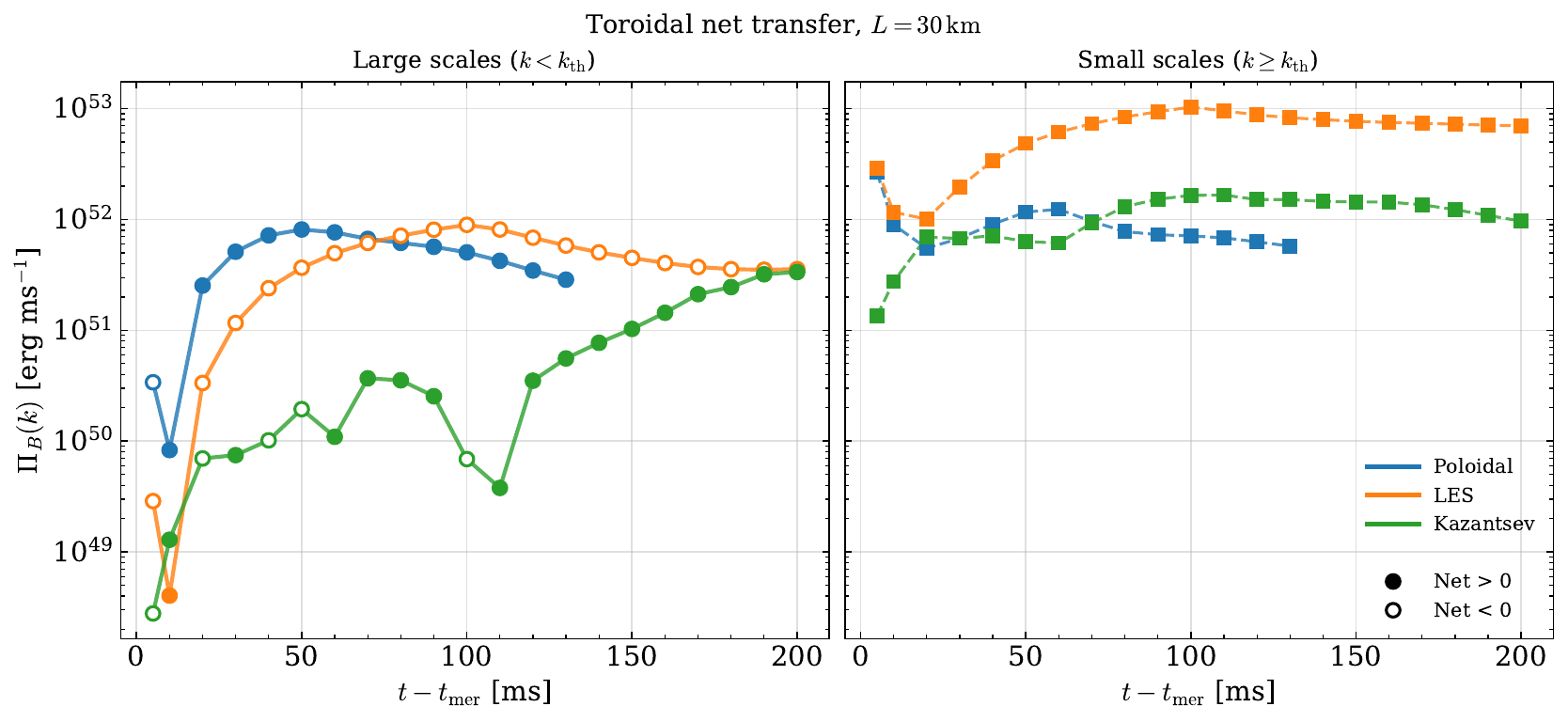} \\
	\includegraphics[width=0.9\linewidth]{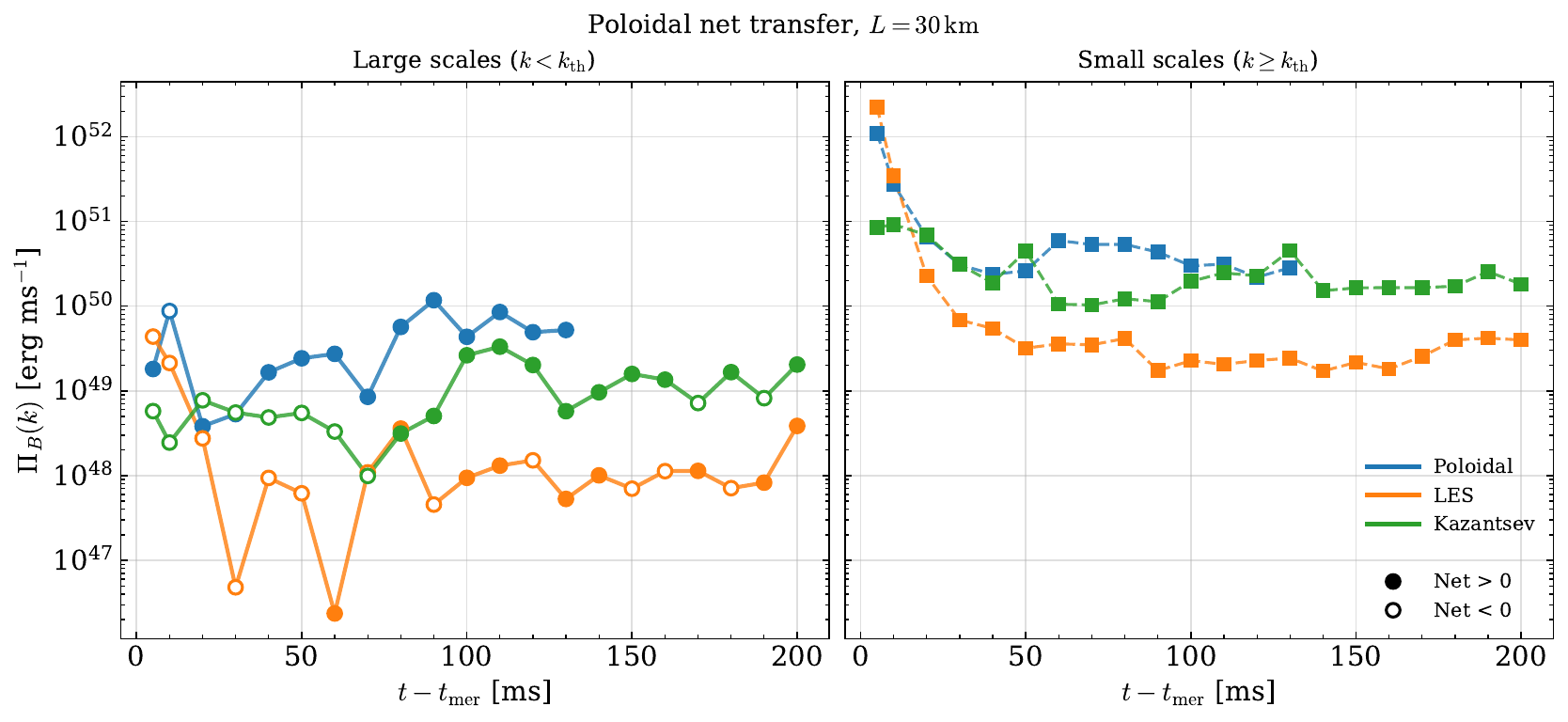}
	\caption{\textit{Toroidal (top) and poloidal (bottom) net transfer.} Time evolution of the isotropic-equivalent net transfer at large scales ($k<k_{\rm th}$, left column) and small scales ($k\geq k_{\rm th}$, right column). Absolute values are shown, with filled (empty) markers for positive (negative) values. The threshold is $k_{\rm th}\simeq 10^{-5}\,\mathrm{cm^{-1}}$ (wavelength $\lambda_{\rm th}=2\pi/k_{\rm th}\simeq 6\,\mathrm{km}$), and results are averaged over $k_{\rm th}\in[0.8,\,2]\times10^{-5}\,\mathrm{cm^{-1}}$, i.e.\ $\lambda_{\rm th}\in[3,\,8]\,\mathrm{km}$. The spectral analysis is carried out in a box of half-width $30\,\mathrm{km}$.}
	\label{fig:net_transfer_tor_pol_L30}
\end{figure*}

\Cref{fig:net_transfer_tor_pol_L30} shows the large- and small-scale net transfer rates as a function of time.
We take $k_{\rm th}\approx 10^{-5}\,\rm cm^{-1}$, which lies between the spectral peaks of the large-scale and LES runs (cf.\ \cref{sec:spectral_evol}) and corresponds to $\lambda_{\rm th}=2\pi/k_{\rm th}\approx 6\,\rm km$.
To reduce the dependence on this choice, we average the results over $k_{\rm th}\in[0.8,\,2]\times10^{-5}\,\rm cm^{-1}$, i.e.\ $\lambda_{\rm th}\in[3,\,8]\,\rm km$.
The \emph{toroidal large-scale} net transfer differs strongly across the runs.
In the Poloidal run, it rises quickly to $\approx10^{52}\,\rm erg\,ms^{-1}$ and is positive throughout the evolution.
The LES run reaches comparable absolute values, but with a negative sign throughout.
The Kazantsev run is one to two orders of magnitude lower during the first $100\,\rm ms$, mostly negative until $\approx 60\,\rm ms$ and mostly positive afterwards.
From $t\approx 110\,\rm ms$ the Kazantsev net transfer grows steadily and, by $t\gtrsim 170\,\rm ms$, reaches values comparable to those of the large-scale run.
This is consistent with the delayed growth of the magnetic characteristic scale (cf.\ \cref{fig:ch_scale_magnetic}).
The \emph{poloidal large-scale} net transfer shows less pronounced differences between runs.
It is one to four orders of magnitude smaller than the toroidal one, depending on the run.
It is predominantly positive for the Poloidal run, while for the other runs it fluctuates in sign.
At \emph{small scales}, the net transfer is positive in all runs.
The toroidal small-scale transfer is comparable in the Kazantsev and Poloidal runs, while the LES run is about an order of magnitude larger.
The poloidal small-scale transfer, after an initial transient, is similar across the Poloidal and Kazantsev runs and lower in the LES run.

The differences between the runs are even more pronounced in the large-scale share of the net transfer than in the net transfer itself, particularly for the toroidal component.
In the Poloidal run, $f_L$ rises to $\approx 0.4$ by $t\approx 30\,\rm ms$ and stays around $0.35$--$0.45$ for the rest of the run.
Large scales therefore receive a substantial fraction of the net toroidal transfer and gain energy consistently.
In all the other runs, $|f_L|\lesssim 0.1$ until $t\approx 150\,\rm ms$, i.e.\ the small-scale net transfer dominates.
At later times, $f_L$ remains slightly negative in the LES run up to $200\,\rm ms$.
In the Kazantsev run, it grows steadily and reaches $\approx 0.25$ at $200\,\rm ms$, approaching the large-scale run values.
For the poloidal component, $|f_L|\lesssim 0.2$ throughout the evolution of every run.
In the LES and Kazantsev runs, $f_L$ oscillates around zero, indicating no clear trend in the poloidal transfer.
In the Poloidal run, $f_L$ is instead predominantly positive, with values of $\approx 0.1$--$0.2$ after $\approx 90\,\rm ms$, indicating a more definite trend.

\begin{figure}
	\centering
	\includegraphics[width=\linewidth]{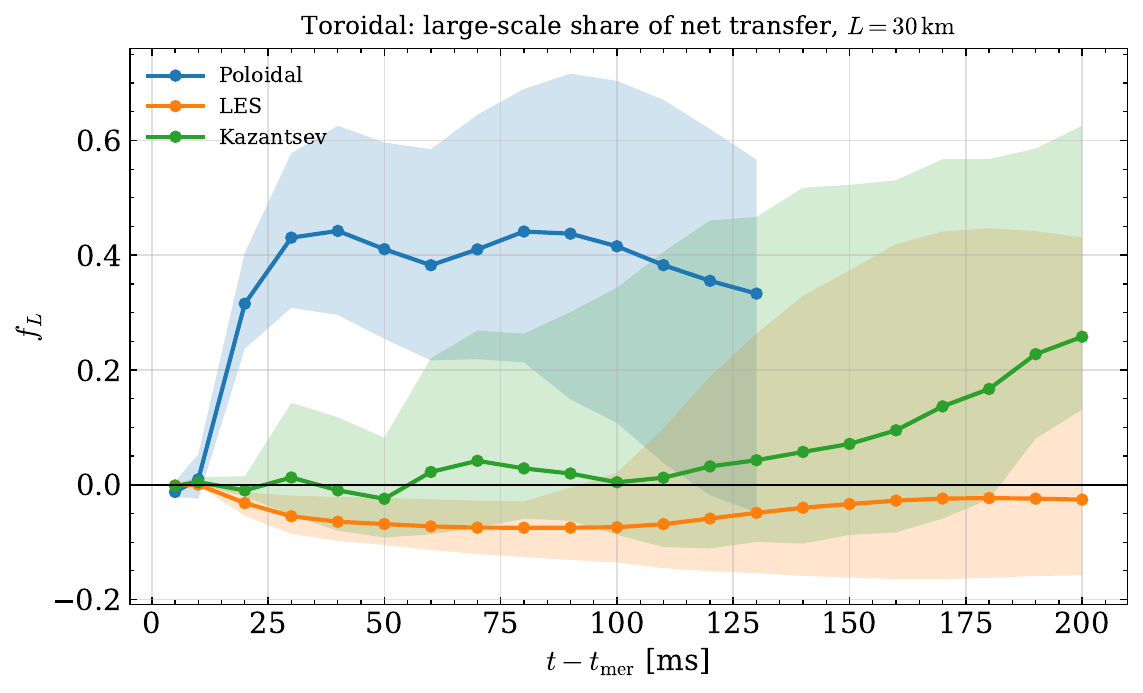}\\
	\includegraphics[width=\linewidth]{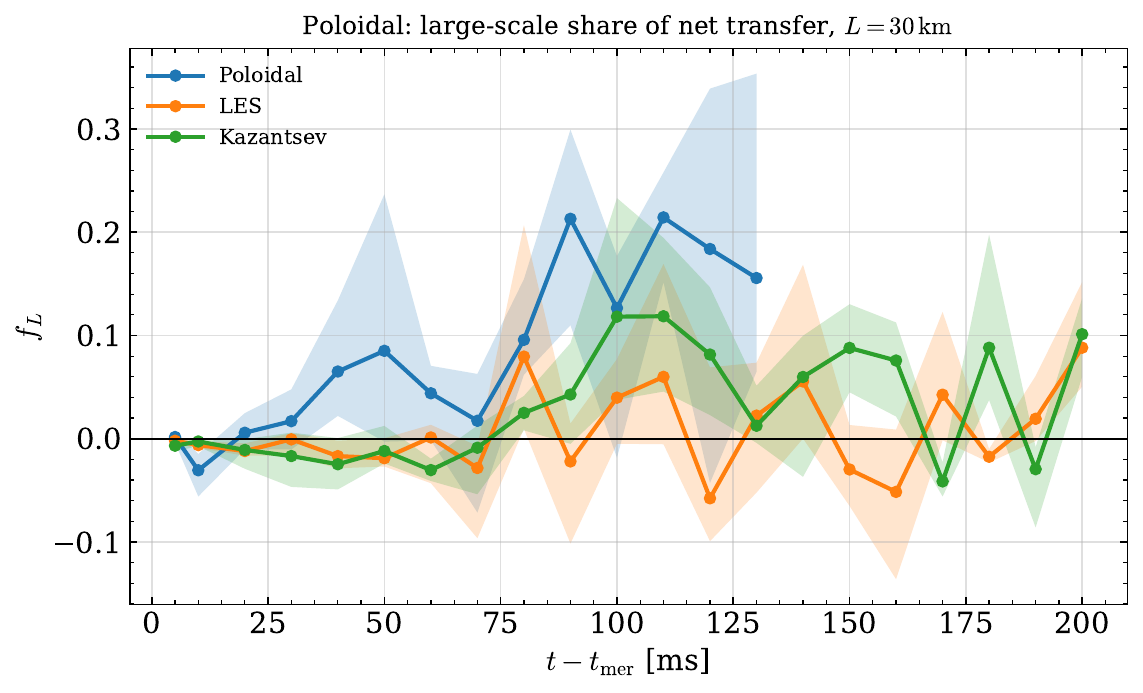}
    \caption{\textit{Large-scale share of the net transfer for the toroidal (top) and poloidal (bottom) components.} Time evolution of $f_L$ for the Poloidal, Kazantsev and LES simulations. Solid lines show the mean over $k_{\rm th}\in[0.8,\,2]\times10^{-5}\,\mathrm{cm^{-1}}$, i.e.\ $\lambda_{\rm th}=2\pi/k_{\rm th}\in[3,\,8]\,\mathrm{km}$, and shaded bands the minimum--maximum range. The spectral analysis is carried out in a box of half-width $30\,\mathrm{km}$.}
	\label{fig:large_scale_share_tor_pol_L30}
\end{figure}

In summary, the transfer functions complement the spectral evolution discussed above.
The spectra are computed from a region clipped out of the full simulation domain, so their evolution is also affected by the rest of the simulation.
The transfer functions, in contrast, are computed from the data within the box and thus only account for the contribution of the modes that fit in it.
They show how the non-linear terms of the induction equation redistribute magnetic energy among these modes, and thereby drive the part of the spectral evolution that is internal to the box.
In the Poloidal run, the toroidal net transfer is consistently directed into large scales, which gain energy from early times; this is consistent with the formation of the toroidal peak and the rapid growth of the magnetic characteristic scale.
In the LES run, large scales instead lose energy on net throughout the evolution, and in the Kazantsev runs the large-scale net transfer is smaller and changes sign.
The Kazantsev run develops a sustained large-scale gain only after $\approx 110\,\rm ms$, approaching the large-scale run values at $t\gtrsim 170\,\rm ms$.
This indicates that the topology of the (large amplitude) initial magnetic field affects the spectral evolution and the transfer of energy over a long time after merger, well beyond the early post-merger phase.
The net transfer and, in particular, the large-scale share $f_L$ differentiate the runs more clearly than the spectra alone.
In the large-scale run $f_L\approx 0.4$ from $\approx 30\,\rm ms$ after merger, whereas in both the LES and the new LES-calibrated Kazantsev runs the net transfer is dominated by small scales ($|f_L|\lesssim 0.1$) for $t\lesssim 150\,\rm ms$.
This sets the Kazantsev runs apart from the baseline Poloidal run.

\section{Conclusions and outlook}\label{sec:conclusions}

Despite significant recent progress, several aspects of the magnetic field evolution in long-lived BNS merger remnants remain unsettled. 
Of particular interest for our understanding of jet-launching physics are the mechanisms that amplify the field from realistic initial strengths, the resulting field topology, and the way in which the required large-scale component is built up. 
MHD turbulence is both a key player in this respect, as it underpins most of the physical mechanisms driving the evolution, and a key challenge.
Even partially resolving it requires high resolution, which is computationally expensive, particularly when following the evolution over long timescales. 

Quantitative modelling of the merger dynamics requires numerical relativity simulations, which, however, are only as faithful as the physics they incorporate and clearly depend on the initial conditions.
As the pre-merger magnetic field configuration is largely unknown \cite{Bilous2019,pons2026magnetic}, the magnetic field initial data in particular are often somewhat ad hoc and idealised. 
A key open question is therefore how this choice affects the subsequent evolution. 
Some works indicate that the magnetic field initial data can have a measurable effect on several aspects of it, from jet launching to gravitational-wave emission (see, for instance, \cite{Gutierrez2026magneticconfig,cook2026magneticconfig} and references therein). 
Others (involving some of the present authors), however, showed that the initial conditions are largely erased by turbulent amplification \cite{AguileraMiret2022universality,aguilera2025robustness}. 
Importantly, the latter result is obtained by initialising the magnetic field with realistic strengths and following its turbulent amplification with a LES scheme. 
Furthermore, long-term LES evolutions suggest that the onset of conditions favourable to jet launching is delayed \cite{AguileraMiret2024}.

To shed light on these aspects, in this work we compare long-term simulations of long-lived BNS merger remnants that differ only in their initial magnetic field. 
In particular, we propose to initialise the magnetic field with the so-called ``Kazantsev'' spectrum, which is the expected outcome of the initial KHI-driven turbulent dynamo, and has been observed in several higher-resolution studies of this phase, both with and without subgrid modelling \cite{Palenzuela2022,gutierrez2026turbulentdynamo_zoomin,kiuchi2026magnetar}. 
As none of the new Kazantsev runs considered here includes subgrid modelling, we can compare these simulations with a baseline run with a strong, purely poloidal initial magnetic field, without the comparison being affected by differences in the numerical scheme. 
Furthermore, we calibrate the initial data of the Kazantsev runs so that the spectral properties of the magnetic field are quantitatively comparable to those of the previous LES run presented in \cite{AguileraMiret2024}.
As fully resolving the KHI-driven dynamo phase is (at the very least) extremely expensive \cite{beattie2026KHI,RadiceHawke2024review}, our strong-field set-up represents a practical alternative that allows us to bypass this phase entirely.
The resolution requirements are then far less daunting, so that we can explore long timescales at moderate resolution and computational cost. 
Naturally, since this pragmatic approach ultimately hinges on high-resolution simulations of the KHI-driven dynamo phase, it is essential that the latter capture this phase correctly.

The analysis and comparison of the different runs focus on the magnetic-field properties.
Overall, the Kazantsev runs confirm the delay in reaching conditions favourable to jet launching previously observed in long-term LES~\cite{AguileraMiret2024}.
We find a delay of $\O(100\,\mathrm{ms})$ in multiple complementary diagnostics: the relativistic inverse-$\beta$ parameter, which measures the magnetic-field strength, the associated Poynting-flux luminosity, and the characteristic length scale of the magnetic field.
This delay is somewhat shorter than that reported in~\cite{AguileraMiret2024}, where, however, both the binary parameters and the EoS were different.
We then analyse in detail the evolution of the poloidal and toroidal spectra, along with the associated transfer functions.
While both the Poloidal magnetic-field run and the Kazantsev run are toroidally dominated, the toroidal spectrum grows faster in the former and develops a well-defined peak as early as $\approx 30\,\mathrm{ms}$ after merger, a feature absent in the latter.
The poloidal spectrum is fairly flat from the outset in the Poloidal run, growing more mildly than the toroidal one, whereas in the Kazantsev run it grows more slowly still, flattening and reaching comparable values only $\approx 150\,\mathrm{ms}$ after merger.
The transfer functions confirm these differences, even more clearly in terms of the large-scale share of the net transfer.
The toroidal transfer is consistently directed towards large scales in the Poloidal run, while in the Kazantsev run it initially oscillates in sign, becoming positive and comparable in value only at late times.
The poloidal transfer is much weaker and differs less between the runs, although it is predominantly positive in the Poloidal run and fluctuates more in sign in the Kazantsev one.
We stress that these spectral diagnostics characterise the differences between the runs, and are consistent with the delay discussed above.

The delay found in the Kazantsev run, which includes no subgrid model and differs from the Poloidal run only in the initial magnetic field, shows that this choice along is sufficient to delay the onset of conditions favourable to jet launching.
Therefore the delay of the LES run of \cite{AguileraMiret2024} cannot be attributed solely to the numerical setup, such as the resolution or the numerical scheme.
At the same time, the delay is somewhat shorter in the Kazantsev run than in the lES run, so other differences between the two (e.g.\ the numerical scheme, the binary parameters or the EoS) may also contribute; disentangling their respective roles lies beyond the scope of this work.
In any case, the imprint of the initial data on the magnetic dynamics persists for $\O(100\,{\rm ms})$ after merger.

Overall, our results indicate that initialising the simulations with a strong magnetic field can be a practical strategy to explore the long-term behaviour and physics of merger remnants at limited computational cost.
However, this shortcut should be taken with care as the choice of initial data can leave a long-lasting imprint on the subsequent dynamics, which depends not only on the magnitude of the initial field but also on its topology.
When a strong initial field is adopted, a configuration with a Kazantsev-like spectrum therefore appears preferable, as it better mimics the conditions found in studies of the initial amplification phase.
Such studies, which require high resolution and are consequently limited to short time-scales, and long-term simulations at moderate resolution can thus play complementary roles, with the former informing the initial data of the latter.

\begin{acknowledgments}
TC was supported through the Spanish program Unidad de Excelencia María de Maeztu CEX2020-001058-M, as well as by a postdoctoral contract of the Margalida Comas programme (ref. POSTDOC2025-046), funded by the Conselleria d'Educació i Universitats (Direcció General d'Universitats, Recerca i Ensenyaments Artístics Superiors) of the Government of the Balearic Islands and co-funded by the European Union through the European Social Fund Plus (ESF+), ESF+ Programme of the Balearic Islands 2021-2027. 
CP was supported by projects PID2022-138963NB-I00 and PID2025-168215NB-I00, and DV was supported by project PID2025-172309OB-I00, all funded by the Spanish Ministry of Science, Innovation and Universities (MCIN/AEI/10.13039/501100011033).
RA-M is funded by the European Research Council (ERC) Advanced Grant INSPIRATION under the European Union's Horizon 2020 research and innovation program (Grant agreement No. 101053985) and by the Deutsche Forschungsgemeinschaft (DFG, German Research Foundation) under the Germany Excellence Strategy 'Quantum Universe' - 390833306.
The authors thankfully acknowledge the computer resources at MareNostrum and the technical support provided by Barcelona Supercomputing Center (RES-AECT-2025-2-0024 and RES-AECT-2026-1-0002). 
\end{acknowledgments}

\section*{AI Use Disclosure}

During preparation of this work, the authors used Claude (Anthropic) to assist with code debugging and language editing. 
The authors reviewed, verified, and take full responsibility for all content in the manuscript.

\appendix

\section{Spectra calculation details}\label[appendix]{app:Spectradetails}

We here provide additional details on the calculation of the spectra reported and discussed in the main text (cf.~\cref{sec:spectral_evol}).
Following \cite{Carrasco2020gradient} (see also \cite{Durran2017spectra}), after clipping the numerical data to a given Cartesian box, we compute its Fast Fourier Transform (FFT) with standard python routines, suitably parallelized via MPI for speed-up.
We then compute the power in each Fourier mode and sum it over annular shells in $\vec k$-space, to obtain an isotropic-equivalent spectrum that is a function of the wavenumber only.
For the present work, we have updated the spectra calculation routines to improve the accuracy of the resulting spectra.

Two aspects must be kept in mind when computing isotropic-equivalent spectra.
First, while annular sums in $\vec k$-space can always be computed numerically, the resulting spectrum is physically meaningful only for isotropic fields.
This can be checked by verifying that the one-dimensional integrated power spectra along the three axes are reasonably similar.
These are obtained by taking the FFT along a given axis and integrating over the remaining ones.
Explicitly, taking a scalar field $u$ as an example,
\begin{equation}
    P_x(k_l) = \frac{1}{2\pi} \sum_{jk} |\tilde u_{l,jk}|^2 \;, \qquad \tilde u_{l,jk} = \sum_i u_{ijk}\, e^{-i k_l x_i} \;,
\end{equation}
where $x_i = iL/N $ and $k_l = 2\pi l /L$ with $L$ the side of the box and $N$ the number of grid points per direction, and we want to make sure that $P_x \simeq P_y\simeq P_z$.

The second aspect is that the isotropic-equivalent spectrum $\veps(k)$ must be normalized so that it corresponds to the energy budget in physical space.
This means we want the Parseval identity to be satisfied,
\begin{equation}
    \frac{2\pi}{L} \sum_k \veps_k = \left(\frac{L}{N}\right)^3\sum_{ijk} |u_{ijk}|^2 = \left(\frac{L}{N^2}\right)^3\sum_{lmn} |\tilde u_{lmn}|^2  \;.
\end{equation}
To ensure this, we divide the wavevectors into shells in $\vec k$-space.
With $\Delta k = 2\pi/L$,
\begin{equation}
    |k_{lmn}| = \sqrt{k_l^2 + k_m^2 + k_n^2 } = \sqrt{l^2 + m^2 + n^2}\,\Delta k \;, 
\end{equation}
and
\begin{equation}
    |k_{lmn}| \le N_{\rm max}\Delta k \;,\quad N_{\rm max} = \sqrt{3}N/2 \;,
\end{equation}
we define the annular shells as
\begin{multline}
     R_p = \Bigg\{l,m,n \in \left[-\frac{N}{2},\frac{N}{2}\right) \text{ such that } \\|k_{lmn}| \in \left[p-\frac{1}{2},p+\frac{1}{2}\right)\,\Delta k\Bigg\} \;,
\end{multline}
where $p = 0,1,2, \ldots, N_{\rm max}$.
Rearranging the sum
gives the Parseval-consistent isotropic power spectrum
\begin{equation}
    \veps_k = \frac{L}{2\pi} \left(\frac{L}{N^2}\right)^3\sum_{lmn\in R_k} |\tilde u_{lmn}|^2 = \frac{1}{2\pi} \left(\frac{L^4}{N^6}\right)\sum_{lmn\in R_k} |\tilde u_{lmn}|^2 \;,
\end{equation}
where the last expression holds for an unnormalized forward transform (the default ``backward'' convention of standard FFT libraries), as in the definition of $\tilde u$ above.
The main difference with respect to the spectra calculation used in previous works is that we now evaluate the sum directly, as opposed to introducing a shell-mean wavenumber and averaging over each shell.
We have found this to be extremely accurate numerically as the Parseval identity is satisfied to machine precision. 
We follow similar arguments to compute the normalization of the isotropic-equivalent transfer functions discussed in \cref{sec:spectral_transfer}.

We have detailed the above discussion for scalar fields, although it extends readily to vector fields (summing the power over components).
For vector fields such as the magnetic field, we also want to decompose the spectrum into poloidal and toroidal contributions.
We define this split directly in $\vec k$-space, by introducing at each wavevector an orthonormal basis (here defined in terms of the cylindrical notion of poloidal--toroidal decomposition)
\begin{equation}
    \hat e_L = \hat k \;, \quad \hat e_T = \frac{\hat z\times \hat k}{|\hat z\times \hat k|} \;, \quad \hat e_P = \hat e_T \times \hat e_L \;,
\end{equation}
and decomposing the transformed magnetic field accordingly.
The rationale is that the poloidal and toroidal components (as well as the longitudinal one, for non-solenoidal fields) are orthogonal at each wavevector, so that for a solenoidal field
\begin{equation}\label{eq:spectral_additivity_poltor}
    \vec B_T(\vec k)\cdot \vec B_P(\vec k) = 0 \ \ \ \Longrightarrow \ \ \ |\vec B(\vec k)|^2 = |\vec B_T(\vec k)|^2 + |\vec B_P(\vec k)|^2 \;.
\end{equation}
This is crucial, as it means that the total power spectrum is decomposed into the sum of a toroidal and a poloidal spectrum, and that this decomposition is meaningful at each $\vec k$.
We stress that this differs from computing the spectra of the toroidal and poloidal components of the magnetic field as defined in physical space, e.g. $\vec B_P = (B^R, 0, B^z)$ and $\vec B_T = (0,B^\varphi,0)$.
Toroidal and poloidal spectra defined in this way would not preserve the spectral additivity property in \cref{eq:spectral_additivity_poltor}: the cylindrical orthonormal basis depends on position, which introduces trigonometric factors that induce mode mixing in $\vec k$-space.
We have verified that our numerical implementation satisfies the additivity property to machine precision, at every individual wavenumber $k$.

\section{Additional Kazantsev runs}\label[appendix]{app:kaz_low_HR}

\begin{figure}
	\centering
    \includegraphics[width=\linewidth]{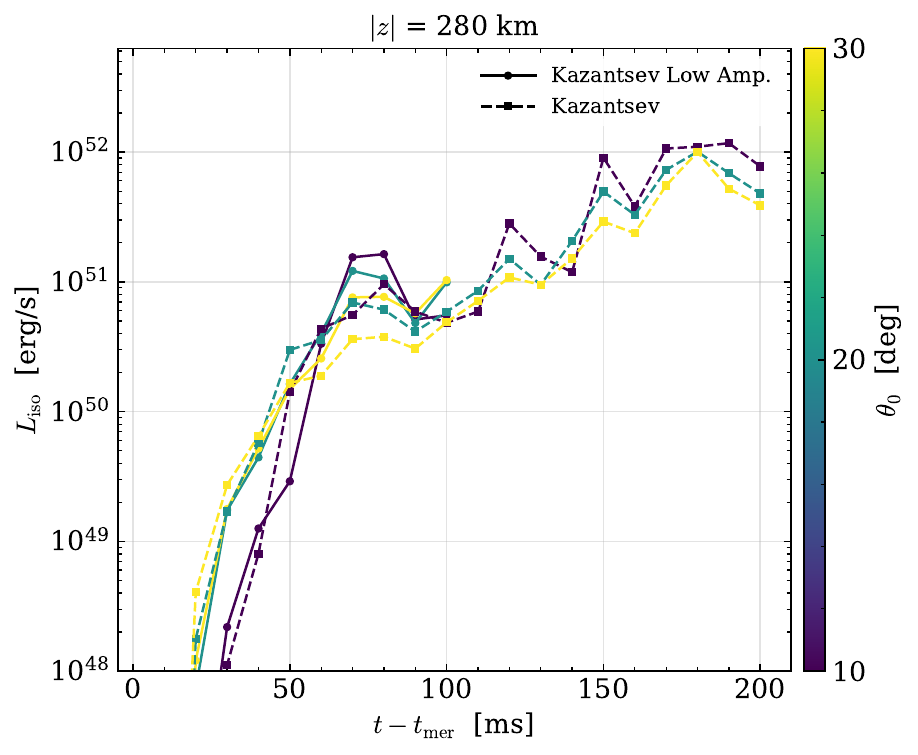}
    \caption{\textit{Isotropic-equivalent vertical Poynting luminosity for the Kazantsev runs.} Electromagnetic luminosity $L_{\rm iso}$ as a function of time through a double cone of half-opening angle $\theta_0 = 10^\circ,\,20^\circ,\,30^\circ$ (colour), at $|z|=280\,{\rm km}$ from the centre of mass, for the Kazantsev low-amplitude (solid) and Kazantsev (dashed) simulations. The two runs follow the same trend over the times they have in common.}
    \label{fig:KazLow_poynting}
\end{figure}

In this appendix we discuss two additional simulations with Kazantsev magnetic field initial data, listed in \cref{tab:sim_summary}, which complement the Kazantsev run of the main text.
Both have a lower initial amplitude ($\max B = 4\cdot 10^{15}\,{\rm G}$, compared to $10^{16}\,{\rm G}$). 
The first has the same resolution as the runs of the main text ($120\,{\rm m}$ on the finest mesh-refinement level), while the second has double resolution ($60\,{\rm m}$ on the finest level).
Their purpose is twofold: to show that the lower-amplitude run follows the same trends as the Kazantsev run discussed in the main text, and to show that the spectral calibration to the LES run is robust with respect to resolution.
Given these aims, we did not evolve these simulations until quasi-stationarity or until conditions favourable to jet launching are reached.

\begin{figure}
	\centering
    \includegraphics[width=\linewidth]{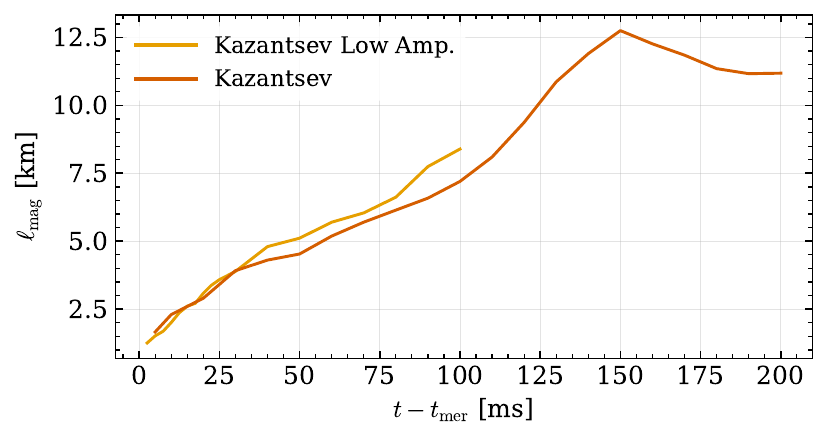}
    \caption{\textit{Magnetic characteristic length scale for the Kazantsev runs.} Evolution of the magnetic characteristic length scale $\ell_{\rm mag}$ as a function of time after merger, for the Kazantsev low-amplitude (orange) and Kazantsev (red) simulations. The two runs follow the same trend over the times they have in common.}
    \label{fig:KazLow_lmag}
\end{figure}

To illustrate the first point, \cref{fig:KazLow_poynting} shows the Poynting luminosity at a representative vertical distance of $|z|=280\,{\rm km}$ from the centre of mass.
Over the times the two runs have in common, the luminosities of the two Kazantsev runs are comparable for all the double-cone half-opening angles considered.
Similarly, \cref{fig:KazLow_lmag} compares the evolution of the magnetic characteristic length scale.
Also in this case the two runs follow similar trends, which supports the robustness of the results reported in the main text.

\begin{figure*}
	\centering
    \includegraphics[width=0.85\linewidth]{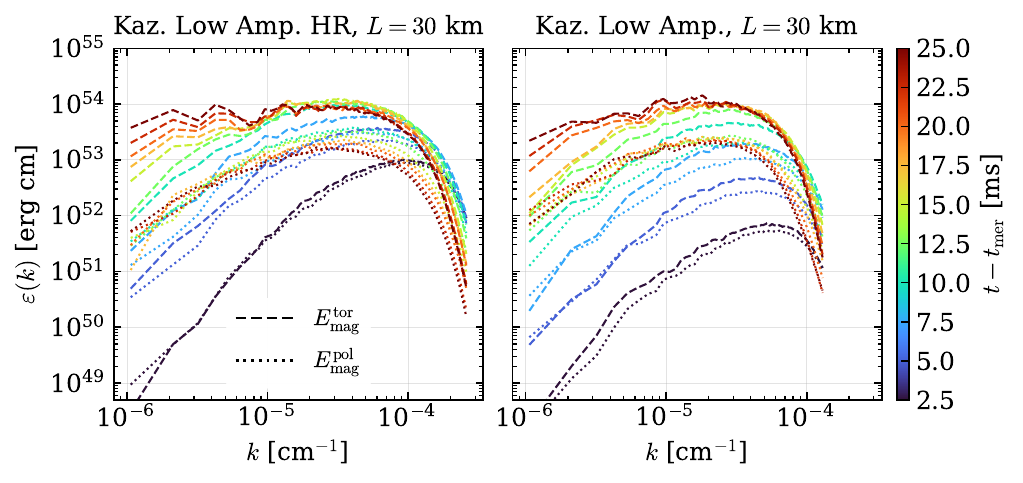}
    \caption{\textit{Resolution check of the Kazantsev low-amplitude run.} Toroidal (dashed) and poloidal (dotted) magnetic spectra in a box of side $L=30\,{\rm km}$, at times between $2.5$ and $25\,{\rm ms}$ after merger (colour), for the double-resolution run (left, $60\,{\rm m}$ on the finest level) and for the run at the standard resolution used in this work (right, $120\,{\rm m}$). The spectra of the double-resolution run grow faster in the first stages of the post-merger evolution, but from $\approx 10\,{\rm ms}$ onwards the spectra of the two runs are in good agreement, which indicates that the spectral calibration to the LES run is robust with respect to the resolution.}
    \label{fig:HR_check_spectra}
\end{figure*}

To illustrate the second point, \cref{fig:HR_check_spectra} compares the magnetic spectra of the double-resolution low-amplitude run with those of the standard-resolution one.
Since the Kazantsev runs are calibrated to the LES run in terms of their spectral properties, it is important to verify that these properties do not change with resolution.
The double-resolution run shows spectra that grow faster in the first stages of the post-merger evolution, but from $\approx 10\,{\rm ms}$ onwards the spectra of the two runs are in good agreement.

\section{Funnel averages: inverse plasma parameter and magnetization}\label[appendix]{app:funnel_averages}

In the main text (cf.\ \cref{sec:results}) we compared the simulations through the isotropic-equivalent Poynting luminosity and through two-dimensional visualisations of the plasma inverse beta parameter.
Here we expand on this with a more quantitative diagnostic: the mean value of selected quantities within double cones of given vertical extent and half-opening angle.
These are the same double cones used to compute the electromagnetic luminosity.

\begin{figure*}
    \centering
    \includegraphics[width=0.8\linewidth]{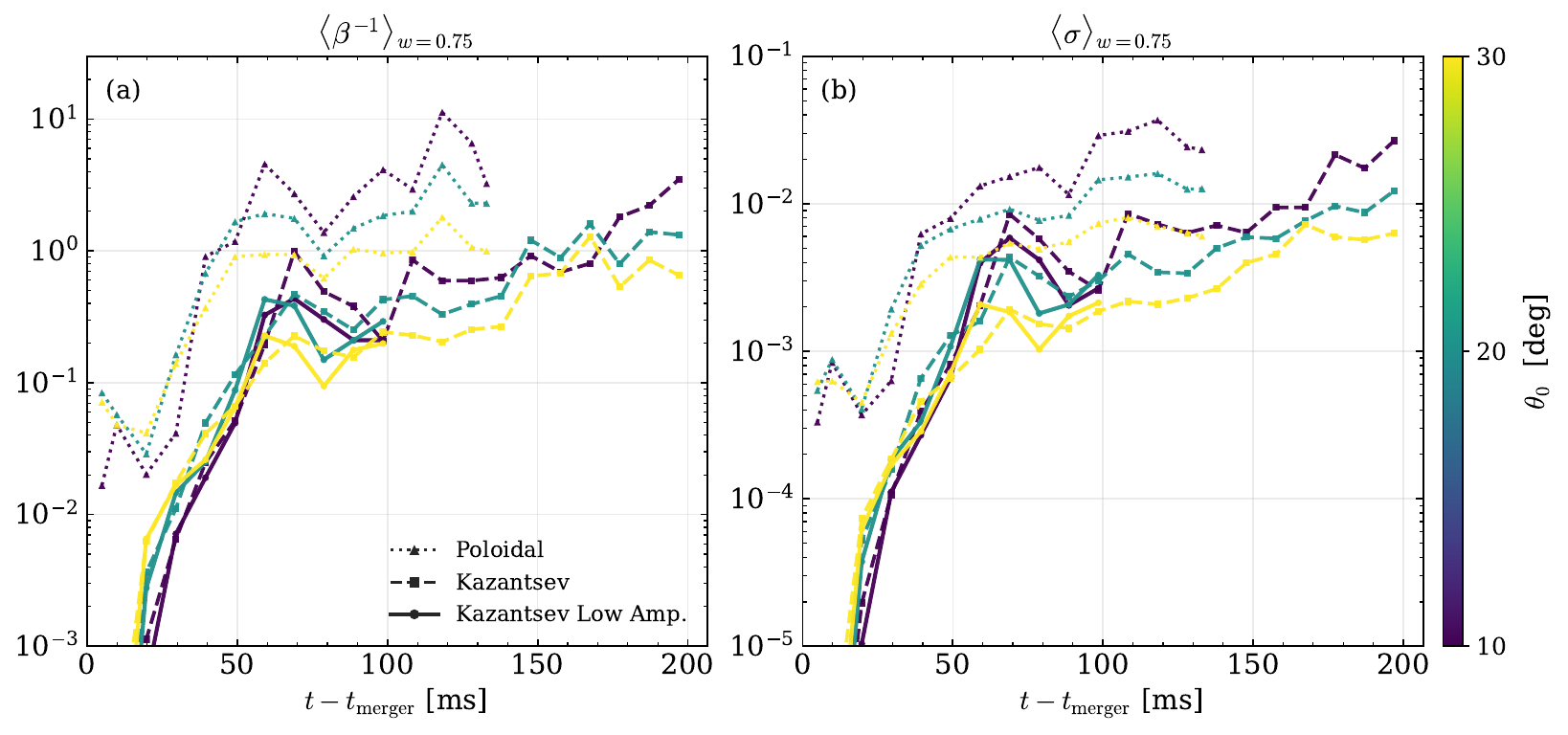}
    \caption{\textit{Funnel-averaged inverse plasma beta and magnetisation.} Time evolution of (a) $\langle\beta^{-1}\rangle$ and (b) $\langle\sigma\rangle$ for the Kazantsev Low Amp.\ (solid), Kazantsev (dashed) and Poloidal (dotted) simulations, with colours denoting the funnel half-opening angle $\theta_{0}$. Averages are computed within double cones aligned with the orbital axis and extending up to $|z|=300\,\rm km$, as $\langle x \rangle = \mathrm{AM}^{w}\,\mathrm{GM}^{1-w}$, where AM and GM are the arithmetic and geometric means and $w = 0.75$.}
    \label{fig:conical_averages_all}
\end{figure*}

In \cref{fig:conical_averages_all} we show the mean values of $\beta^{-1}$ and of the closely related magnetisation
\begin{equation}
    \sigma = \frac{b^2}{\rho h} = \frac{b^2}{\rho(1+e) + p} \;.
    \label{eq:magnetization}
\end{equation}
We do not include the magnetic contribution to the energy density in the enthalpy, since the resulting magnetisation is the quantity that enters the Bernoulli criterion, which is key to understanding jet-launching conditions.
The figure further confirms the trends observed in \cref{fig:inv_beta_all} and \cref{fig:poynting_all}.
The Poloidal run starts from much larger values and its mean $\beta^{-1}$ reaches the critical value of $1$ for the smaller opening angles already at $\approx 50\,\rm ms$ after merger.
The Kazantsev run reaches values comparable to those of the Poloidal run from $\gtrsim 150\,{\rm ms}$ after merger, while the curves of the Kazantsev low-amplitude run largely overlap with those of the Kazantsev run over the times they have in common.
These statements hold for all the plotted quantities and opening angles.
In contrast with the isotropic-equivalent luminosity, the curves for different opening angles do not overlap here, but they follow similar trends.
Curves for smaller angles fluctuate more, since their averages are computed over fewer data points, and they take systematically larger values, as expected given that the axis of the funnel is the most strongly magnetised and least dense region.

We also note that, while $\beta^{-1}$ reaches values above the critical threshold, the corresponding magnetisation remains small.
This is likely related to the absence of neutrino transport in the runs considered here, which is expected to play a role in clearing the funnel of baryons.
Indeed, the main difference between the magnetisation, \cref{eq:magnetization}, and the plasma parameter, \cref{eq:relinverse_beta}, is that the denominator of the former also contains the rest-mass and internal-energy density, and not only the pressure.
Finally, since the plotted quantities are ratios, their arithmetic averages are sensitive to a few individual outliers and may therefore not be fully representative.
To mitigate this, we compute both the arithmetic and the geometric mean, and report in the figures a log-space interpolation between the two.

\bibliography{references}

\end{document}